\documentclass[11pt]{article}
\usepackage[a4paper,margin=30mm]{geometry}
\usepackage{amsmath,amssymb,amsthm,mathtools}
\usepackage{microtype}
\usepackage{booktabs,array}
\usepackage[hidelinks]{hyperref}
\usepackage[capitalize,nameinlink]{cleveref}
\usepackage{xcolor}
\newtheorem{theorem}{Theorem}[section]
\newtheorem{conjecture}[theorem]{Conjecture}
\newtheorem{proposition}[theorem]{Proposition}
\newtheorem{lemma}[theorem]{Lemma}
\newtheorem{corollary}[theorem]{Corollary}
\theoremstyle{definition}
\newtheorem{definition}[theorem]{Definition}
\newtheorem{example}[theorem]{Example}
\theoremstyle{remark}
\newtheorem{remark}[theorem]{Remark}

\crefname{conjecture}{Conjecture}{Conjectures}
\crefname{remark}{Remark}{Remarks}
\crefname{example}{Example}{Examples}
\crefname{table}{Table}{Tables}
\crefname{lemma}{Lemma}{Lemmas}

\newcommand{\F}{\mathbb F}
\newcommand{\E}{\mathbb E}
\newcommand{\K}{\mathbb K}
\newcommand{\LL}{\mathbb L}
\newcommand{\cA}{\mathcal A}
\newcommand{\cB}{\mathcal B}
\newcommand{\cC}{\mathcal C}
\newcommand{\cE}{\mathcal E}
\newcommand{\cM}{\mathcal M}
\newcommand{\cS}{\mathcal S}
\newcommand{\cT}{\mathcal T}
\newcommand{\cV}{\mathcal V}
\newcommand{\cZ}{\mathcal Z}
\newcommand{\Max}{\mathfrak M}
\newcommand{\rk}{\operatorname{rk}}
\newcommand{\wt}{\operatorname{wt}}
\newcommand{\rowsp}{\operatorname{rowsp}}
\newcommand{\GKP}{\operatorname{GKP}}
\newcommand{\MRD}{\operatorname{MRD}}
\newcommand{\Unif}{\operatorname{Unif}}
\newcommand{\Gab}{\operatorname{Gab}}

\title{Random Puncturings of MRD Codes and the Ultimate GM--MRD Conjecture}
\author{Ferdinando Zullo\thanks{Dipartimento di Matematica e Fisica,
Universit\`a degli Studi della Campania ``Luigi Vanvitelli'', Caserta,
Italy. E-mail: \texttt{ferdinando.zullo@unicampania.it}}}
\date{}

\begin{document}
\maketitle

\begin{abstract}
Guo, Xing, Yuan and Zhang conjectured that the generic-kernel-pattern
property of Gabidulin codes, the rank-metric analogue of the GM--MDS
property of Reed--Solomon codes, is shared by random puncturings of
arbitrary maximum rank distance (MRD) codes. We prove this Ultimate
GM--MRD conjecture whenever the base field $\F_q$ has at least $k$
elements, where $k$ is the dimension of the code. Let $\cC$ be an
arbitrary $[N,k]$ MRD code over $\F_{q^m}$ and let $A$ be a uniformly
random full-rank $N\times n$ matrix over $\F_q$. Then $\cC A$ attains
every generic kernel pattern except with probability exponentially
small in $N$, with an explicit bound that is uniform in $m$ and in
$\cC$. By higher-order duality, the dual of $\cC A$ is average-radius
list decodable up to the generalized Singleton bound for every list
size. Applied to full-length Gabidulin codes, the theorem also gives a
proof of the GM--MRD theorem for Gabidulin codes with random evaluation
points that does not use linearized polynomials. The proof combines two
ingredients. The first is {a low-degree determinant attached to each maximal generic kernel
pattern, based on the matrix representation of Guo, Xing, Yuan and Zhang;
we show that it is nonzero and has degree at most $k-1$ in each block
of variables.} The
second is a Schwartz--Zippel lemma for MRD codes, proved by additive
polarization: a nonzero polynomial of degree less than $k$ in each
block rarely vanishes at random points of the $q$-system of an MRD
code, even though these points form an exponentially small subset of
the ambient space.
\end{abstract}



\section{Introduction}\label{sec:introduction}

Rank-metric codes are often described as $q$-analogues of
Hamming-metric codes. Subsets become subspaces, cardinalities become dimensions, and
evaluations of polynomials become evaluations of linearized
polynomials. Delsarte~\cite{Delsarte} and, independently,
Gabidulin~\cite{Gabidulin} constructed the rank-metric counterparts of
Reed--Solomon codes, and since then the dictionary between the two
metrics has proved remarkably reliable. Whenever a structural property
of Reed--Solomon codes is understood, two questions follow. What is its
rank-metric shadow? And does the property belong to a particular
algebraic family, or to optimal codes as such?

This paper answers the second question for the rank-metric form of the
GM--MDS property, the generic attainment of kernel patterns. Over base
fields with at least $k$ elements, this property is not a privilege of
Gabidulin codes: a random $\F_q$-linear puncturing of \emph{any} MRD
code has it, with probability exponentially close to one. Along the
way we prove a Schwartz--Zippel lemma for MRD codes
(\cref{thm:SZ-MRD}), which may be of independent interest.

\subsection{The rank and the Hamming metrics}\label{subsec:dictionary}

Let $\E/\F_q$ be a field extension. An $[N,k]_{\E/q}$ code is a
$k$-dimensional $\E$-linear subspace $\cC\leq\E^N$, whose minimum
distance may be measured in the Hamming metric or in the rank metric.
To compare the two, we associate with a word
$c=(c_1,\ldots,c_N)\in\E^N$ the $\F_q$-linear map
\[
 f_c:\F_q^N\longrightarrow\E,\qquad
 f_c(z)=cz=\sum_{j=1}^Nz_jc_j .
\]
Since $f_c(e_j)=c_j$ for the standard basis vectors
$e_1,\ldots,e_N$ of $\F_q^N$, the Hamming weight of $c$ and its rank
weight $\wt_R(c)=\dim_q\langle c_1,\ldots,c_N\rangle_q$ are given by
\begin{equation}\label{eq:two-weights}
 \wt_H(c)=N-\bigl|\{j\in[N]:e_j\in\ker f_c\}\bigr|,
 \qquad
 \wt_R(c)=N-\dim_q\ker f_c,
\end{equation}
where the second identity is \cref{lem:basic-MRD}(1). Equivalently,
$N-\wt_H(c)$ is the largest dimension of a coordinate subspace
$\langle e_j:j\in S\rangle_q$, $S\subseteq[N]$, contained in
$\ker f_c$, whereas $N-\wt_R(c)$ is the largest dimension of an
arbitrary subspace contained in $\ker f_c$. In particular,
$\wt_R(c)\leq\wt_H(c)$. Denoting by $d_H(\cC)$ and $d_R(\cC)$ the
minimum Hamming and rank weights of the nonzero codewords, the
Singleton bound gives
\[
 d_R(\cC)\leq d_H(\cC)\leq N-k+1
\]
for every $[N,k]_{\E/q}$ code with $k\geq1$. The code $\cC$ is MDS if
$d_H(\cC)=N-k+1$, and MRD if $d_R(\cC)=N-k+1$. By
\eqref{eq:two-weights}, $\cC$ is MDS if and only if, for every nonzero
$c\in\cC$, the kernel of $f_c$ contains no coordinate subspace of
dimension $k$; and $\cC$ is MRD if and only if, for every nonzero
$c\in\cC$, the kernel of $f_c$ contains no subspace of dimension $k$,
that is, $\dim_q\ker f_c\leq k-1$. Hence every MRD code is MDS.

Both conditions admit a geometric formulation. Let
$G\in\E^{k\times N}$ be a generator matrix of $\cC$, with columns
$g_1,\ldots,g_N$. Every nonzero codeword is of the form $\xi G$ with
$0\neq\xi\in\E^{1\times k}$, and $f_{\xi G}(x)=\xi(Gx)$ for
$x\in\F_q^N$. Write $\xi^\perp=\{y\in\E^k:\xi y=0\}$ for the
hyperplane defined by $\xi$. In the Hamming metric, $\xi G$ vanishes
in position $j$ if and only if $g_j\in\xi^\perp$. Hence $\cC$ is MDS
if and only if every hyperplane of $\E^k$ contains $g_j$ for at most
$k-1$ indices $j$; in the language of projective systems, at most
$k-1$ of the points $\langle g_j\rangle_{\E}$ of
$\mathrm{PG}(k-1,\E)$, counted with multiplicity, lie on any
hyperplane. In the rank metric, the relevant object is the
$\F_q$-subspace
\[
 U=\{Gx:x\in\F_q^N\}=\langle g_1,\ldots,g_N\rangle_q\leq\E^k.
\]
The image of $f_{\xi G}$ is $\xi(U)$, so \cref{lem:basic-MRD}(1)
gives $\wt_R(\xi G)=\dim_qU-\dim_q(U\cap\xi^\perp)$. Since an MRD
code satisfies $\dim_qU=N$ by \cref{lem:basic-MRD}(2), it follows
that $\cC$ is MRD if and only if $\dim_qU=N$ and
\[
 \dim_q(U\cap H)\leq k-1
 \qquad\text{for every hyperplane $H$ of $\E^k$.}
\]
The subspace $U$, which depends on the choice of $G$ only up to the
action of $\mathrm{GL}_k(\E)$, is the \emph{$q$-system} associated
with $\cC$~\cite{SheekeyVdV,Randrianarisoa,ABNR}.

Puncturing has the same description in both metrics. Let $\cC$ be
MRD, and let $A\in\F_q^{N\times n}$ have rank $n\geq k$, with columns
$a_1,\ldots,a_n$. The word $cA=(f_c(a_1),\ldots,f_c(a_n))$ records
the restriction of $f_c$ to the column space of $A$. By
\cref{lem:basic-MRD}(3), $\cC A=\{cA:c\in\cC\}$ is an
$[n,k]_{\E/q}$ MRD code with generator matrix $GA$. Its $q$-system
$\{GAy:y\in\F_q^n\}$ is the image of the column space of $A$ under
$x\mapsto Gx$, an $n$-dimensional $\F_q$-subspace of $U$. If the
columns of $A$ are distinct standard basis vectors
$e_{j_1},\ldots,e_{j_n}$, then $\cC A$ is the code obtained from
$\cC$ by deleting the coordinates outside $\{j_1,\ldots,j_n\}$, and
its projective system consists of the points
$\langle g_{j_1}\rangle_{\E},\ldots,\langle g_{j_n}\rangle_{\E}$.
Thus puncturing in the Hamming metric restricts the maps $f_c$ to a
coordinate subspace of $\F_q^N$, while puncturing in the rank metric
restricts them to an arbitrary $n$-dimensional subspace.
\Cref{tab:dictionary} summarizes these correspondences, together with
those used in the rest of the paper.

\begin{table}[t]
\centering
\small
\caption{Correspondences between the Hamming and the rank metric.
Here $\cC$ is an $[N,k]_{\E/q}$ code with generator matrix $G$ and
columns $g_1,\ldots,g_N$, $c\in\cC$, and the optimality conditions
are required for every nonzero $c$. In the rows on weights,
optimality, puncturing and patterns, the Hamming-metric notion is
obtained from the rank-metric one by restriction to coordinate
subspaces of $\F_q^N$.}
\label{tab:dictionary}
\renewcommand{\arraystretch}{1.2}
\begin{tabular}{@{}>{\raggedright\arraybackslash}p{0.46\textwidth}
                >{\raggedright\arraybackslash}p{0.46\textwidth}@{}}
\toprule
\textbf{Hamming metric} & \textbf{Rank metric}\\
\midrule
$\wt_H(c)=N-|\{j:e_j\in\ker f_c\}|$
 & $\wt_R(c)=N-\dim_q\ker f_c$\\
zero set $\{j:c_j=0\}\subseteq[N]$
 & kernel $\ker f_c\leq\F_q^N$\\
MDS: $\ker f_c$ contains no coordinate subspace of dimension $k$
 & MRD: $\dim_q\ker f_c\leq k-1$\\
MDS: each hyperplane contains $g_j$ for at most $k-1$ indices $j$
 & MRD: $\dim_qU=N$ and $\dim_q(U\cap H)\leq k-1$ for each
 hyperplane $H$, where $U=\{Gx:x\in\F_q^N\}$\\
puncturing: $\cC\mapsto\cC A$, the columns of $A$ distinct standard
 basis vectors
 & puncturing: $\cC\mapsto\cC A$, $A\in\F_q^{N\times n}$ of rank $n$\\
Reed--Solomon codes, Vandermonde matrices
 & Gabidulin codes, Moore matrices\\
generic zero patterns:
 $\bigl|\bigcap_{i\in I}S_i\bigr|\leq k-|I|$
 & generic kernel patterns:
 $\dim_q\bigcap_{i\in I}V_i\leq k-|I|$\\
GM--MDS theorem~\cite{Lovett,YH-MDS}
 & GM--MRD theorem~\cite{GXYZ}\\
$\operatorname{GZP}(\ell)$, $\operatorname{MDS}(\ell)$,
 $\text{LD-}\!\operatorname{MDS}(\ell)$~\cite{BGM-tensor,BGM,Roth}
 & $\GKP_q(\ell)$, $\MRD_q(\ell)$,
 $\text{LD-}\!\MRD_q(\ell)$~\cite{GXYZ}\\
Ultimate GM--MDS conjecture~\cite{BDG}
 & Ultimate GM--MRD conjecture~\cite{GXYZ}\\
\bottomrule
\end{tabular}
\end{table}

\subsection{From sparse generator matrices to list decoding}

The story begins in the Hamming metric with a question about sparse
generator matrices: which patterns of zeros can the rows of a generator
matrix of an $[n,k]$ MDS code exhibit? Suppose row $i$ must vanish on
$S_i\subseteq[n]$. For every nonempty $I\subseteq[k]$, the rows indexed
by $I$ are then $|I|$ independent codewords vanishing on
$T=\bigcap_{i\in I}S_i$. In an MDS code, such codewords form a space of
dimension $\max\{k-|T|,0\}$, which forces the Hall-type condition
$|\bigcap_{i\in I}S_i|\leq k-|I|$ for all nonempty $I\subseteq[k]$.
Over large fields, a random matrix with the prescribed zeros shows that
the condition is also sufficient. Dau, Song and Yuen conjectured that
it suffices over every field with at least $n+k-1$ elements, and
reduced this to an algebraic statement: a generalized Reed--Solomon
code with the prescribed zeros can always be found~\cite{DSY}. This
GM--MDS conjecture was proved independently by Lovett and by Yildiz and
Hassibi~\cite{Lovett,YH-MDS}.

What began as a question about sparse matrices turned out to describe
the generic behaviour of Reed--Solomon codes. Brakensiek, Gopi and
Makam introduced higher-order MDS codes, whose column spans intersect
as those of a generic matrix do~\cite{BGM-tensor}; see
also~\cite{Roth}. They proved~\cite{BGM} that three properties are equivalent,
after passing to the dual for the last one: attaining every generic
zero pattern of order at most $\ell$, the higher-order MDS property,
and average-radius list decodability up to the generalized Singleton
bound of Shangguan and Tamo~\cite{ShangguanTamo}. Combined with
GM--MDS, this shows that generic Reed--Solomon codes attain the
generalized Singleton bound for every list size, and that random
Reed--Solomon codes over sufficiently large fields achieve
list-decoding capacity~\cite{BGM}.

The rank-metric theory has followed the same route. Yildiz and Hassibi
showed that Gabidulin codes attain every generic zero
pattern~\cite{YH-Gab}. Guo, Xing, Yuan and Zhang then took the
$q$-analogue step~\cite{GXYZ}. Row $i$ is now required to vanish on an
$\F_q$-subspace $V_i\leq\F_q^n$, the Hall condition becomes
$\dim_q\bigcap_{i\in I}V_i\leq k-|I|$, and zero patterns are the kernel
patterns made of coordinate subspaces. Guo, Xing, Yuan and Zhang
introduced the properties $\GKP_q(\ell)$ and $\MRD_q(\ell)$ and proved
that they are equivalent to each other and, after duality, to optimal
average-radius list decodability in the rank metric. They also
established a GM--MRD theorem for symbolic Gabidulin codes, and
deduced that random Gabidulin codes over large extensions attain the
generalized Singleton bound. In the corrected version of~\cite{GXYZ},
the GM--MRD theorem assumes $q\geq k-1$ and the list-decoding theorem
for $[n,k]$ codes assumes $q\geq n-k-1$, while the equivalence
theorems hold for every $q$.

This last application is where the dictionary stops being routine.
Reed--Solomon codes are list decodable up to the Johnson
radius~\cite{GS}. By contrast, Raviv and Wachter-Zeh exhibited families
of Gabidulin codes with exponentially large lists at every radius
beyond half the minimum distance~\cite{RavivWZ}; see
also~\cite{WZ13}. Similar obstructions were later found for
generalized Gabidulin codes and other MRD codes, and for rank-metric
codes containing them~\cite{TrombettiZullo,SantonastasoZullo}.
Before~\cite{GXYZ}, it was not known whether any Gabidulin code is list
decodable beyond the unique decoding radius. Rank-metric codes are also
closely tied to linear-algebraic pseudorandomness: for instance,
linear MRD codes are equivalent to lossless two-source rank
condensers~\cite{FG15}.

\subsection{The ultimate conjectures}

The GM--MDS and GM--MRD theorems concern specific algebraic families.
Brakensiek, Dhar and Gopi extended GM--MDS to all polynomial codes and
their duals, and then asked whether polynomials are needed at
all~\cite{BDG}. Their Ultimate GM--MDS conjecture states that if $n$ of
the $N$ columns of a generator matrix of an arbitrary $[N,k]$ MDS code
are selected at random, the resulting code is
$\operatorname{MDS}(\ell)$ for every $\ell$ with probability
$1-o_N(1)$. If true, the GM--MDS phenomenon would be a property of MDS
codes rather than of polynomials. To our knowledge, this conjecture is
open.

Guo, Xing, Yuan and Zhang proposed the rank-metric
analogue~\cite{GXYZ}. Selecting $n$ of the $N$ coordinates is replaced
by selecting $n$ independent directions in $\F_q^N$. For $N\geq n$, put
\[
 \cA_{N,n}=\{A\in\F_q^{N\times n}:\rk_qA=n\},
\]
and for $\cC\leq\F_{q^m}^N$ define $\cC A=\{cA:c\in\cC\}$. The columns
of $A$ restrict the maps $f_c$, $c\in\cC$, to the subspace they span;
in the language of $q$-systems, $\cC A$ corresponds to a random
$n$-dimensional $\F_q$-subspace of the $q$-system of $\cC$. The
property $\GKP_q(\ell)$ is invariant under $D\mapsto DB$ for
$B\in\operatorname{GL}_n(\F_q)$, which acts on kernel patterns by
$V_i\mapsto B^{-1}V_i$. Hence the events considered below depend only
on the column space of $A$, a uniformly random $n$-dimensional subspace
of $\F_q^N$: the $q$-analogue of a uniformly random $n$-subset of
$[N]$.

We use the following uniform form of the conjecture of~\cite{GXYZ}, in
which the suprema over the extension degree and over the starting code
are taken inside the limit{; its relation with the original
formulation is discussed right after the statement}.

\begin{conjecture}[Ultimate GM--MRD conjecture~\cite{GXYZ}]
\label[conjecture]{conj:ultimate}
Fix a prime power $q$ and integers $2\leq k<n$. Then
\begin{equation}\label{eq:conjecture}
 \lim_{N\to\infty}\ \sup_{m\geq N}\
 \sup_{\substack{\cC\leq\F_{q^m}^{N}\\
                  \cC\text{ is }[N,k,N-k+1]_{q^m/q}\text{ MRD}}}
 \Pr_{A\sim\Unif(\cA_{N,n})}
 \bigl[\cC A\text{ is not }\GKP_q(k)\bigr]=0.
\end{equation}
\end{conjecture}

In~\cite{GXYZ} the conjecture is stated informally: an arbitrary
$[N,k]$ MRD code is punctured by a randomly sampled full-rank matrix
$A\in\F_q^{N\times n}$, and the punctured code should be
$\GKP_q(\ell)$ for all $\ell\geq1$ with probability $1-o_N(1)$. Which
parameters stay fixed as $N\to\infty$ is left implicit. In
\cref{conj:ultimate} we fix $q$, $k$ and $n$, take $A$ uniform on
$\cA_{N,n}$, and place the suprema over $m$ and $\cC$ inside the
limit. For fixed $q$, $k$ and $n$, this implies the statement
of~\cite{GXYZ} along every choice of extension degrees $m_N\geq N$ and
MRD codes $\cC_N\leq\F_{q^{m_N}}^N$. The restriction $m\geq N$ is no
loss, since for $k<N$ an $[N,k,N-k+1]_{q^m/q}$ code exists only when
$m\geq N$ (\cref{rem:scope}). The conclusion $\GKP_q(k)$ is equivalent
to $\GKP_q(\ell)$ for all $\ell\geq1$, because a kernel pattern has
order at most $k$. The cases excluded by $2\leq k<n$ are elementary:
for $k=1$ the only generic pattern is $(\{0\})$, and for $k=n$ the
code $\cC A=\F_{q^m}^n$ attains every generic pattern by
{Rado's theorem~\cite{Rado}}. Finally, if the conjecture of~\cite{GXYZ} is read
with $n$ growing with $N$, \cref{conj:ultimate} does not cover it;
\cref{thm:main}, however, remains nontrivial for $n$ up to a constant
multiple of $N/(\tau_{p,k}2^{k-1}k^2)$.

\subsection{Main results}

Our main result proves \cref{conj:ultimate} whenever $q\geq k$, with an
explicit exponential rate. Recall from \cref{def:GKP} that a code is
$\GKP_q(k)$ if it is MRD and attains every generic kernel pattern.

\begin{theorem}\label{thm:main}
Fix $2\leq k<n$ and a prime power $q=p^e\geq k$, and put
$\tau_{p,k}=1+\lfloor\log_p(k-1)\rfloor$. For every $N\geq n$, every
$m\geq N$, every $[N,k,N-k+1]_{q^m/q}$ MRD code $\cC\leq\F_{q^m}^N$,
and $A\sim\Unif(\cA_{N,n})$,
\begin{equation}\label{eq:main-bound}
 \Pr\bigl[\cC A\text{ is not }\GKP_q(k)\bigr]
 \leq C_{q,k,n}\, q^{-(N-k+1)/(\tau_{p,k}2^{k-1})},
\end{equation}
where $C_{q,k,n}$ depends only on $q$, $k$ and $n$, and
\begin{equation}\label{eq:constant}
 C_{q,k,n}\leq 4^{k+2}(n-k)\,q^{k(k-1)(n-k+1)}.
\end{equation}
Consequently $\cC A$ is $\GKP_q(\ell)$, equivalently
$\MRD_q(\ell)$, for every $\ell\geq1$ with probability tending to one
exponentially fast in $N$.
\end{theorem}

The loss in the
exponent depends on $k$ alone, and the characteristic enters only
through the number $\tau_{p,k}$ of Frobenius layers, which equals $1$
as soon as $p\geq k$. In particular, \eqref{eq:main-bound} is
nontrivial once $N$ exceeds a constant multiple of
$\tau_{p,k}2^{k-1}k^2n$, so for fixed $k$ the length $n$ of the
punctured code may even grow linearly with $N$. For $k=2$ every MRD
code is already $\GKP_q(2)$ (\cref{rem:scope}); the first nontrivial
case is $k=3$, where \cref{thm:main} covers every $q\geq3$.

Two consequences follow. Puncturing a full-length Gabidulin code by a
random full-rank matrix produces a Gabidulin code whose evaluation
points are uniform among the $\F_q$-independent tuples, so
\cref{thm:main} yields the GM--MRD theorem for Gabidulin codes with
random evaluation points when $q\geq k$ (\cref{cor:gabidulin}). The
required extension degree is linear in $n$, as in~\cite{GXYZ}, but
carries an extra factor $\tau_{p,k}2^{k-1}$
(\cref{rem:gabidulin-comparison}). Through the higher-order duality
of~\cite{GXYZ}, the dual of $\cC A$ is average-radius list decodable up
to the generalized Singleton bound, simultaneously for every list size
and with the same failure probability (\cref{cor:list-decoding}). Given
the negative results for Gabidulin codes recalled above, it is
noteworthy that optimal list decodability in the rank metric can be
obtained from an \emph{arbitrary} MRD code by a random $\F_q$-linear
puncturing followed by duality. We stress, however, that this
consequence is {most} meaningful for fixed $k$, where the dual code
has rate $1-k/n$ tending to one. {It also applies at a fixed rate
$k/n$, but then the hypothesis $q\geq k$ forces the base field to grow
linearly with $n$, and \eqref{eq:main-bound} is nontrivial only when
$N$, and hence $m$, is exponential in $n$. In this regime} the results
of~\cite{GXYZ,GXYZ25} on Gabidulin codes are much stronger (see
\cref{subsec:related,sec:list-decoding}).

The main probabilistic tool is the following anti-concentration
statement. If $G$ generates an $[N,k]$ MRD code over $\F_{q^m}$, the points $Gx$,
$x\in\F_q^N$, form an associated $q$-system of the code: an
$N$-dimensional $\F_q$-subspace of $\F_{q^m}^k$, with $q^N$ elements.

\begin{theorem}[A Schwartz--Zippel lemma for MRD codes]
\label{thm:SZ-MRD}
Let $q=p^e\geq k\geq2$, let $\cC\leq\F_{q^m}^N$ be an
$[N,k,N-k+1]_{q^m/q}$ MRD code with generator matrix
$G\in\F_{q^m}^{k\times N}$, and let $t\geq1$. Let $P$ be a nonzero
polynomial with coefficients in $\F_{q^m}$ in $t$ blocks
$Y^{(1)},\ldots,Y^{(t)}$ of $k$ variables each, of total degree at most
$k-1$ in the variables of each block. If $x_1,\ldots,x_t$ are
independent and uniform on $\F_q^N$, then
\[
 \Pr\bigl[P(Gx_1,\ldots,Gx_t)=0\bigr]
 \leq t\cdot2^{1/4}\,q^{-(N-k+1)/(\tau_{p,k}2^{k-1})}.
\]
\end{theorem}

For a single linear polynomial $P(Y)=\xi Y$, the event $\xi Gx=0$ has
probability exactly $q^{-\wt_R(\xi G)}$. Thus, in degree one, the
minimum distance governs the estimate: the MRD property says precisely
that every nonzero linear polynomial vanishes with probability at most
$q^{-(N-k+1)}$, whereas a code containing a codeword of rank weight $w$
has a linear polynomial vanishing with probability $q^{-w}$.
\Cref{thm:SZ-MRD} extends the degree-one statement to polynomials of
degree up to $k-1$ in each block, at the price of a constant factor in
the exponent. It should be compared with the
Schwartz--Zippel lemma~\cite{DeMilloLipton,Schwartz,Zippel}, which would require evaluation points that are
uniform in $\F_{q^m}^k$: sampling $x\in\F_q^N$ uses only $N\log_2q$
random bits, instead of the $km\log_2q\geq kN\log_2q$ bits of a uniform
point of $\F_{q^m}^k$, and the minimum distance of the code is what
compensates for this. As in the Schwartz--Zippel lemma, the hypothesis
$q\geq k$ relates the size of the base field to the degree.
{This hypothesis cannot be removed: for Gabidulin codes with
$q\leq k-1$, a nonzero polynomial of degree $q\leq k-1$ vanishes on the
whole $q$-system (\cref{rem:SZ-sharp}). The proof of \cref{thm:SZ-MRD}
also applies to arbitrary rank-metric codes, with the minimum rank
distance in place of $N-k+1$, and to every degree less than $q$ in each
block, with a correspondingly modified exponent
(\cref{rem:SZ-general}).}

Geometrically, \cref{thm:SZ-MRD} with $t=1$ says that the $q$-system
$U=\{Gx:x\in\F_q^N\}$ of an MRD code is evasive not only for
hyperplanes but also for hypersurfaces of low degree: if $q\geq k$,
every hypersurface of $\F_{q^m}^k$ of degree at most $k-1$ contains at
most a fraction $2^{1/4}q^{-(N-k+1)/(\tau_{p,k}2^{k-1})}$ of the points
of $U$. For hyperplanes, the corresponding fraction is at most
$q^{-(N-k+1)}$, and this is exactly the MRD property.

\subsection{Further related work}\label{subsec:related}

\paragraph{Random puncturing in the Hamming metric.}
The Hamming analogue of puncturing a full-length Gabidulin code is the
choice of random evaluation points for a Reed--Solomon code. Brakensiek,
Gopi and Makam showed that such codes attain the generalized Singleton
bound over exponentially large fields~\cite{BGM}. Allowing a gap
$\varepsilon$ to the bound, Guo and Zhang reduced the field size to
quadratic~\cite{GZ23}, and Alrabiah, Guruswami and Li to
linear~\cite{AGL24}. Using the generalized GM--MDS theorem
of~\cite{BDG}, Brakensiek, Dhar, Gopi and Zhang showed that algebraic
geometry codes with random evaluation points achieve list-decoding
capacity over fields of constant size~\cite{BDGZ}. In the rank metric,
Guo, Xing, Yuan and Zhang showed that random Gabidulin codes achieve
list-decoding capacity with an order-optimal column-to-row
ratio~\cite{GXYZ25}; by the erratum in~\cite{GXYZ}, this positive
result requires $q\geq n-k-1$. 
More recently, Yuan and Zhu~\cite{YZ26} removed the restriction
on the base field for capacity-achieving random Gabidulin codes,
showing that, for every prime power $q\geq 2$, random Gabidulin
codes of rate $R$ are $(1-R-\varepsilon,O(1/\varepsilon))$
average-radius list decodable with high probability over
extension fields of degree $m=O(n/\varepsilon^2)$.

These results rely on the specific algebraic structure of
Gabidulin codes. Our approach addresses a different question:
whether the MRD property alone suffices to guarantee that random
puncturings attain every generic kernel pattern. We answer
this question positively for $q\geq k$, obtaining exact
higher-order MRD properties rather than approximate
list-decoding guarantees, at the expense of weaker
quantitative bounds.

\paragraph{Evasive subspaces and hitting sets.}
In finite geometry, an $\F_q$-subspace of $\F_{q^m}^k$ is called
$(h,r)_q$-evasive if it meets every $h$-dimensional
$\F_{q^m}$-subspace in an $\F_q$-subspace of dimension at most
$r$~\cite{BCMT21}; see also~\cite{CMPZ21}. In this language, the
$q$-system of an $[N,k]$ MRD code is $(k-1,k-1)_q$-evasive, and
\cref{thm:SZ-MRD} is a statement about its evasiveness for
hypersurfaces. From the point of view of pseudorandomness, it says that
$U$ is a dense hitting set for nonzero polynomials of degree less than
$k$. Related notions in theoretical computer science include
variety-evasive sets~\cite{DKL14}, which are large sets with small
intersection with every variety of given dimension and degree, and variety evasive subspace families~\cite{Guo21}, which
generalize both hitting sets for polynomial identity testing and
lossless rank condensers~\cite{FG15}. The objects there are explicit
constructions designed to evade all varieties of given dimension and
degree; here the set is a fixed linear object, and its evasiveness
comes from the minimum distance of a code.

\subsection{Organization}

\Cref{sec:preliminaries} collects the facts on MRD codes and kernel
patterns that we need. \Cref{sec:Hall} {uses the matrix representation of~\cite{GXYZ}
to obtain a nonzero pattern determinant and bound its degree.} \Cref{sec:proof}
proves \cref{thm:SZ-MRD,thm:main} and the consequence for Gabidulin
codes. \Cref{sec:list-decoding} derives the list-decoding consequence,
and \cref{sec:open} discusses open problems.

\section{MRD codes and kernel patterns}\label{sec:preliminaries}

This section fixes notation and collects the facts about MRD codes and
kernel patterns used later. Everything is elementary except
\cref{thm:external}, which we recall from~\cite{GXYZ}.

\subsection{Notation}

For a positive integer $t$, write $[t]=\{1,\ldots,t\}$. Throughout,
$\E/\F_q$ is a field extension; in the main theorem
$\E=\F_{q^m}$, but in \cref{sec:Hall} we also need infinite
extensions such as rational function fields. If $T\leq\F_q^n$, let
$T_{\E}=\langle T\rangle_{\E}\leq\E^n$ be its $\E$-span. We write
$\dim_q$ and $\dim_{\E}$ for dimensions over the two fields, and
$\rk_q$ for the rank of an $\F_q$-linear map. Orthogonal complements
in $\F_q^n$ are taken with respect to the standard bilinear form
$u\cdot v=\sum_ju_jv_j$.

\subsection{Rank weight through evaluation maps}

As in \cref{subsec:dictionary}, a word
$c=(c_1,\ldots,c_N)\in\E^N$ defines the $\F_q$-linear map
\[
 f_c:\F_q^N\longrightarrow\E,\qquad
 f_c(z)=cz=\sum_{j=1}^Nz_jc_j,
\]
where $z$ is a column vector. For an $\E$-linear code $\cC\leq\E^N$,
its \emph{evaluation space} is
\[
 \cM(\cC)=\{f_c:c\in\cC\}.
\]
This is the standard associated-system description of a rank-metric
code; see~\cite{SheekeyVdV,Randrianarisoa,ABNR} and
\cite[Proposition~2.9]{BPZ}. These references work over finite fields;
the facts needed here over an arbitrary extension are proved directly in
\cref{lem:basic-MRD}. The rank weight of $c$ is
$\wt_R(c)=\dim_q\langle c_1,\ldots,c_N\rangle_q$, and an
$[N,k]_{\E/q}$ code is MRD if its minimum nonzero rank weight is
$N-k+1$. The rank-metric Singleton bound $d\leq N-k+1$ holds for every
extension $\E/\F_q$: rank weight is at most Hamming weight, so the
usual Hamming Singleton bound applies.

The next lemma collects the elementary MRD facts used later.

\begin{lemma}\label[lemma]{lem:basic-MRD}
Let $\cC\leq\E^N$ be an $[N,k]_{\E/q}$ code generated by
$G\in\E^{k\times N}$.
\begin{enumerate}
\item For every $c\in\E^N$,
\[
 \wt_R(c)=\rk_q f_c,\qquad
 \dim_q\ker f_c=N-\wt_R(c).
\]
Consequently,
\begin{equation}\label{eq:MRD-kernel}
 \cC\text{ is MRD}
 \quad\Longleftrightarrow\quad
 \dim_q\ker f\leq k-1\text{ for every }0\ne f\in\cM(\cC).
\end{equation}
\item The code $\cC$ is MRD if and only if
\begin{equation}\label{eq:MRD-image}
 \dim_{\E}G(U)=\dim_qU
 \quad\text{for every }U\leq\F_q^N\text{ with }\dim_qU\leq k,
\end{equation}
where $G(U)=\langle Gu:u\in U\rangle_{\E}$.
\item If $\cC$ is MRD and $A\in\F_q^{N\times n}$ has rank
$n\geq k$, then $\cC A$ is an $[n,k,n-k+1]_{\E/q}$ MRD code.
\item Let $D\leq\E^n$ be an $[n,k,n-k+1]_{\E/q}$ MRD code, put
$r=n-k$, and let $T\leq\F_q^n$ have dimension $t\geq r$. Then
\begin{equation}\label{eq:section-formula}
 \dim_{\E}(D\cap T_{\E})=t-r.
\end{equation}
\end{enumerate}
\end{lemma}

\begin{proof}
The image of $f_c$ is exactly the $\F_q$-span of the coordinates of
$c$: every value is such a linear combination, and $f_c(e_j)=c_j$.
This proves the first two identities in part~(1). The equivalence
\eqref{eq:MRD-kernel} follows from rank--nullity and the Singleton
bound.

For part~(2), assume first that $\cC$ is MRD. Let
$U\leq\F_q^N$ have dimension $d\leq k$ and extend it to a
$k$-space $W$. If $\dim_{\E}G(W)<k$, a nonzero row vector
$\xi\in\E^k$ annihilates $G(W)$. The nonzero codeword $\xi G$ then has
an associated map whose kernel contains $W$, contrary to
\eqref{eq:MRD-kernel}. Thus $G(W)=\E^k$, so the images of an
$\F_q$-basis of $W$ are $\E$-independent. The subset coming from a
basis of $U$ is also independent, and $\dim_{\E}G(U)=d$.

Conversely, suppose \eqref{eq:MRD-image} holds. If a nonzero codeword
$\xi G$ had rank weight at most $N-k$, its associated map would have a
kernel containing a $k$-space $W$. Then $\xi$ would annihilate
$G(W)=\E^k$, a contradiction. The minimum distance is therefore at
least $N-k+1$, and the Singleton bound gives equality.

For part~(3), write the columns of $A$ as $a_1,\ldots,a_n$ and put
$U=\langle a_1,\ldots,a_n\rangle_q$. Puncturing is restriction to
$U$: the word $cA$ is $(f_c(a_1),\ldots,f_c(a_n))$. If
$0\ne f\in\cM(\cC)$, then $\dim_q\ker f\leq k-1<n=\dim_qU$, so
restriction is injective on the $k$-dimensional space $\cM(\cC)$.
Moreover,
\[
 \dim_q f(U)
 =n-\dim_q(U\cap\ker f)\geq n-k+1.
\]
Thus $\cC A$ has dimension $k$ and minimum rank distance at least
$n-k+1$; the Singleton bound again gives equality.

Finally, both $D$ and $T_{\E}$ lie in $\E^n$, so
\[
 \dim_{\E}(D\cap T_{\E})\geq k+t-n=t-r.
\]
Let $\Theta\in\F_q^{t\times n}$ be a matrix whose rows form a basis of
$T$, and let $\theta_{\E}:\E^t\to T_{\E}$, $y\mapsto y\Theta$, be the
$\E$-linear extension of the corresponding isomorphism
$\F_q^t\to T$. This map preserves rank weight. Indeed, the coordinates
of $y\Theta$ are $\F_q$-linear combinations of those of $y$; conversely,
if $\Theta'\in\F_q^{n\times t}$ satisfies $\Theta\Theta'=I_t$, then
$y=(y\Theta)\Theta'$. Hence
\[
 S=\theta_{\E}^{-1}(D\cap T_{\E})
\]
is a length-$t$ rank-metric code of dimension
$h=\dim_{\E}(D\cap T_{\E})$ and minimum distance at least $r+1$.
If $S\ne0$, the Singleton bound gives $r+1\leq t-h+1$, hence
$h\leq t-r$; the same inequality is immediate if $S=0$. This proves
part~(4).
\end{proof}

Part~(4) says that an MRD code meets every subspace defined over
$\F_q$ in exactly the dimension forced by linear algebra, never more.
{We use this observation in the discussion of the case $k=2$ in \cref{rem:scope}.}

\subsection{Higher-order MRD codes and kernel patterns}

We next recall the higher-order notions of~\cite{GXYZ}. Let
$G\in\E^{k\times n}$ generate an $[n,k]_{\E/q}$ code $D$, and let
$Z=(Z_{ij})$ be the generic $k\times n$ matrix over the rational
function field $\K=\F_q(Z_{11},\ldots,Z_{kn})$. For $V\leq\F_q^n$, set
\[
 G(V)=\langle Gv:v\in V\rangle_{\E},
 \qquad Z(V)=\langle Zv:v\in V\rangle_{\K}.
\]

\begin{definition}\label[definition]{def:higher-order}
For $\ell\geq1$, the code $D$ is $\MRD_q(\ell)$ if, for all
$V_1,\ldots,V_{\ell}\leq\F_q^n$ with $\dim_qV_i\leq k$,
\begin{equation}\label{eq:MRDell}
 \dim_{\E}\bigcap_{i=1}^{\ell}G(V_i)
 =\dim_{\K}\bigcap_{i=1}^{\ell}Z(V_i).
\end{equation}
\end{definition}

In words, $D$ is $\MRD_q(\ell)$ if any $\ell$ of the spaces $G(V)$
intersect exactly as they would for a generic matrix. The right-hand
side of \eqref{eq:MRDell} is the generic intersection dimension. It has
the partition formula
\[
 \dim_{\K}\bigcap_{i=1}^{\ell}Z(V_i)
 =
 \max_{\{I_1,\ldots,I_u\}\,\vdash\,[\ell]}
 \left\{
  \sum_{a=1}^u\dim_q\bigcap_{i\in I_a}V_i-(u-1)k
 \right\},
\]
where the maximum is over partitions of $[\ell]$ into nonempty blocks
\cite[Theorem~1.16]{GXYZ}. We will not use this formula; it is recalled
only to make \cref{def:higher-order} concrete.

\begin{definition}\label[definition]{def:GKP}
A \emph{kernel pattern} is a tuple
$\cV=(V_1,\ldots,V_k)$ of $\F_q$-subspaces of $\F_q^n$. It is
\emph{generic} if
\begin{equation}\label{eq:GKP-inequality}
 \dim_q\bigcap_{i\in I}V_i\leq k-|I|
 \qquad(\varnothing\ne I\subseteq[k]).
\end{equation}
Its \emph{order} is the number of distinct nonzero subspaces among its
entries. For $d\in D$, let $\lambda_d:\F_q^n\to\E$, $v\mapsto dv$. The
code $D$ \emph{attains} $\cV$ if it has an $\E$-basis
$d^{(1)},\ldots,d^{(k)}$ such that $V_i\subseteq\ker\lambda_{d^{(i)}}$
for every $i$. Finally, $D$ is $\GKP_q(\ell)$ if it is MRD and attains
every generic kernel pattern of order at most $\ell$.
\end{definition}

Think of $d^{(1)},\ldots,d^{(k)}$ as the rows of a generator matrix of
$D$: the pattern prescribes, for each row, a subspace on which that row
must vanish. The inequality \eqref{eq:GKP-inequality} is the evident
obstruction. For $U=\bigcap_{i\in I}V_i$, the $|I|$ prescribed rows
must be independent codewords vanishing on $U$, and in an MRD code such
codewords form a space of dimension $k-\dim_qU$ when $\dim_qU\leq k$.
If every $V_i$ is a coordinate subspace
$\langle e_j:j\in S_i\rangle_q$, a kernel pattern is just a zero
pattern $(S_1,\ldots,S_k)$, and \eqref{eq:GKP-inequality} is the
Hall-type condition of \cref{sec:introduction}. A pattern has at
most $k$ distinct nonzero entries, so $\GKP_q(k)$ already means that
every generic kernel pattern is attained.

\begin{theorem}[\cite{GXYZ}]\label{thm:external}
Let $1\leq k\leq n$.
\begin{enumerate}
\item Every generic kernel pattern $(V_1,\ldots,V_k)$ has a generic
enlargement, that is, a generic kernel pattern $(V_1',\ldots,V_k')$
with $V_i\subseteq V_i'$ and $\dim_qV_i'=k-1$ for every $i$.
\item For every extension $\E/\F_q$ and every $\ell\geq1$, an
$[n,k]_{\E/q}$ code is $\GKP_q(\ell)$ if and only if it is
$\MRD_q(\ell)$.
\end{enumerate}
\end{theorem}

These are Corollary~3.2 and Theorem~1.13 of~\cite{GXYZ}; here and
below, numbering refers to the second arXiv version of~\cite{GXYZ},
which contains the authors' erratum. Neither statement depends on $q$:
Corollary~3.2 is a vector-space form of Hall's theorem, proved by pure
linear algebra, and Theorem~1.13 holds without restriction on $q$ in
the corrected version. Part~(2) is used only to translate
\cref{thm:main} into the language of $\MRD_q(\ell)$.
{In \cref{sec:Hall} we also use Proposition~5.1 and Lemma~6.1
of~\cite{GXYZ}. The former holds without restriction on $q$ by the
direct proof in the erratum; in particular, we do not use their
GM--MRD theorem.}

The notions of order, of $\GKP_q(\ell)$, which includes the MRD
requirement, and of attainment agree with those of~\cite{GXYZ}. There,
a code with generator matrix $G$ attains $\cV$ if some invertible
$M\in\E^{k\times k}$, with rows $\mu_1,\ldots,\mu_k$, satisfies
$\mu_iGA_i=0$ for every $i$, where the columns of $A_i$ span $V_i$.
The rows of $MG$ then form a basis as in \cref{def:GKP}, and
conversely. Finally, if a code attains an enlargement as in
part~(1), the same basis attains the original pattern, because each
$V_i$ is contained in $V_i'$. This allows us to focus exclusively on maximal patterns.

\section{A low-degree determinant for generic kernel patterns}\label{sec:Hall}

Throughout this section and the next, put $r=n-k$, $\E=\F_{q^m}$ and
$\cM=\cM(\cC)$. We first normalize the generator matrix of a puncturing
with respect to its first $k$ columns.

\begin{lemma}\label[lemma]{lem:systematic-normalization}
Fix linearly independent $a_1,\ldots,a_k\in\F_q^N$. There is an
$\E$-basis $\psi_1,\ldots,\psi_k$ of $\cM$ such that the $\F_q$-linear map
\begin{equation}\label{eq:Psi}
 \Psi(z)=(\psi_1(z),\ldots,\psi_k(z))^T
\end{equation}
satisfies $\Psi(a_j)=e_j$ for every $j\in[k]$. In particular, $\Psi$
maps $W=\langle a_1,\ldots,a_k\rangle_q$ isomorphically onto $\F_q^k$,
and for arbitrary $x_1,\ldots,x_r\in\F_q^N$ the punctured code
$\cC[a_1\mid\cdots\mid a_k\mid x_1\mid\cdots\mid x_r]$ has generator
matrix
\begin{equation}\label{eq:normalized-generator}
 [I_k\mid\Psi(x_1)\mid\cdots\mid\Psi(x_r)].
\end{equation}
\end{lemma}

\begin{proof}
Let $G$ generate $\cC$. By \cref{lem:basic-MRD}(2) (see also
\cite[Lemma~2.10]{GXYZ}), the matrix $G_0=G[a_1\mid\cdots\mid a_k]$
is invertible. Define $\Psi(z)=G_0^{-1}Gz$; its coordinate functions
form a basis of $\cM$, and $\Psi(a_j)=e_j$ for every $j$.
The remaining assertions follow immediately.
\end{proof}

Call a generic kernel pattern $\cV=(V_1,\ldots,V_k)$ \emph{maximal}
if $\dim_q V_i=k-1$ for every $i$. By \cref{thm:external}(1), it is
enough to treat maximal patterns. Fix such a pattern and choose
$A_i\in\F_q^{n\times(k-1)}$ with columns forming a basis of $V_i$.
Following~\cite[Lemma~6.1]{GXYZ}, for a $k\times n$ matrix $G$ over an
extension of $\F_q$, define the square matrix of order $k(k-1)$
\[
 \mathcal B_{\cV}(G)=
 \begin{pmatrix}
 GA_1&GA_2&0&\cdots&0\\
 GA_1&0&GA_3&\cdots&0\\
 \vdots&\vdots&\vdots&\ddots&\vdots\\
 GA_1&0&0&\cdots&GA_k
 \end{pmatrix},
\]
where the $j$-th block row, for $j=1,\ldots,k-1$, has nonzero
blocks only in block columns $1$ and $j+1$, containing $GA_1$ and
$GA_{j+1}$, respectively. The cited lemma gives
\[
 \dim\bigcap_{i=1}^k G(V_i)
 =\sum_{i=1}^k\dim G(V_i)-\rk\mathcal B_{\cV}(G).
\]
Here dimensions and ranks are taken over the extension field.

Introduce $r$ blocks of $k$ variables
$X^{(a)}=(X_1^{(a)},\ldots,X_k^{(a)})^T$ and put
$X=[X^{(1)}\mid\cdots\mid X^{(r)}]$.
We use the pattern determinant
\begin{equation}\label{eq:Hall-determinant}
 R_{\cV}(X)=\det\mathcal B_{\cV}([I_k\mid X])\in\F_q[X].
\end{equation}

\begin{proposition}[Low-degree determinant]\label[proposition]{prop:Hall-determinant}
The polynomial $R_{\cV}$ has the following properties.
\begin{enumerate}
\item Let $\LL/\F_q$ be an extension and
$x\in\LL^{k\times r}$ such that $D_x=\rowsp_{\LL}[I_k\mid x]$ is MRD.
Then $D_x$ attains $\cV$ if and only if $R_{\cV}(x)\ne0$.
\item The polynomial $R_{\cV}$ is not identically zero.
\item For each $a\in[r]$, the total degree of $R_{\cV}$ in the
variables of $X^{(a)}$ is at most $k-1$. In particular,
\begin{equation}\label{eq:individual-degree}
 \deg_{X_j^{(a)}}R_{\cV}\leq k-1
 \qquad(j\in[k],\ a\in[r]),
\end{equation}
and the total degree is at most $r(k-1)$.
\end{enumerate}
\end{proposition}

\begin{proof}
\emph{Part~(1).} Put $G=[I_k\mid x]$. Since $D_x$ is MRD,
each $G(V_i)$ is a hyperplane of $\LL^k$ by \cref{lem:basic-MRD}(2).
The code attains $\cV$ precisely when one can choose an independent
set of row vectors, one from each annihilator $G(V_i)^\perp$.
Since these annihilators are lines, this is equivalent to
$\bigcap_i G(V_i)=\{0\}$. By~\cite[Lemma~6.1]{GXYZ}, the latter holds
if and only if $\mathcal B_{\cV}(G)$ is nonsingular.

\emph{Part~(2).} The generic code generated by a matrix
$Z=[Z_0\mid Z_1]$ of independent indeterminates is MRD and attains
every generic kernel pattern~\cite[Lemma~2.15 and Proposition~5.1]{GXYZ}.
Here $Z_0$ is the first $k\times k$ block and is invertible over the
rational function field. Since $Z_0^{-1}Z=[I_k\mid Z_0^{-1}Z_1]$
generates the same code, part~(1) gives
$R_{\cV}(Z_0^{-1}Z_1)\ne0$. Thus $R_{\cV}$ is nonzero.

\emph{Part~(3).} Fix $a\in[r]$ and scale $X^{(a)}$ by an indeterminate
$t$. The resulting matrix is $B_0+tB_1$, with $B_0,B_1$ over
$\F_q[X]$. Each $k$-row block of $B_1$ has rank at most one:
the contribution of the scaled column to $GA_i$ is
$X^{(a)}$ times the $(k+a)$-th row of $A_i$, so all columns of
that block are multiples of $X^{(a)}$. There are $k-1$ such blocks,
whence $\rk_{\F_q(X)} B_1\leq k-1$. By multilinearity in the columns,
$\deg_t\det(B_0+tB_1)\leq\rk B_1$: a term using more than
$\rk B_1$ columns from $B_1$ is zero. Since scaling a block by $t$
records its total degree, this proves the required bound. The
individual and total degree bounds follow immediately.
\end{proof}

\section{Anti-concentration and proof of the main theorem}
\label{sec:proof}

We keep the notation of \cref{sec:Hall}. By
\cref{prop:Hall-determinant} and
\cref{lem:systematic-normalization}, the punctured code fails to
attain a maximal pattern $\cV$ only if
\[
 F_{\cV}(x_1,\ldots,x_r)=R_{\cV}\bigl(\Psi(x_1),\ldots,\Psi(x_r)\bigr)
\]
vanishes, where $x_1,\ldots,x_r$ are the non-pivot columns of the
puncturing matrix. The goal of this section is to show that this
happens with exponentially small probability. The plan is as follows. In \cref{subsec:grid} we recall that a
polynomial of low degree in each variable cannot vanish on the grid
$\F_q^k$; since $\Psi$ maps the pivot space onto this grid, the
functions we study are not identically zero. In \cref{subsec:layers}
we introduce the additive functions that appear after polarization:
sums of Frobenius twists of maps in $\cM$, whose fibres are bounded by
the MRD property. In \cref{subsec:polarization} we show that, for a
single random column, finitely many additive differences turn
$Q(\Psi(x))$ into a multilinear form built from such functions, and in
\cref{subsec:cubes} a Cauchy--Schwarz argument over additive cubes
transfers bounds from the multilinear form back to $Q(\Psi(x))$.
\Cref{subsec:one-column,subsec:all-columns} combine these into a bound
for one random column and then reveal the $r$ columns one at a time,
which proves \cref{thm:SZ-MRD}. Finally,
\cref{subsec:proof-main,subsec:gabidulin} prove \cref{thm:main} and
the consequence for Gabidulin codes.

All vector spaces are also viewed over the prime field $\F_p$, where
$q=p^e$. For a function $F$ on an $\F_p$-vector space and a direction
$h$, write
\[
 \Delta_hF(x)=F(x+h)-F(x),\qquad
 \Delta_{h_1,\ldots,h_s}F
 =\Delta_{h_s}\cdots\Delta_{h_1}F.
\]
Difference operators commute, and $\Delta_{h_1,\ldots,h_s}F(x)$ is the
alternating sum of $F$ over the $2^s$ vertices
$x+\sum_i\omega_ih_i$, $\omega\in\{0,1\}^s$, of an additive cube.

\subsection{Finite grids}\label{subsec:grid}

The following fact is standard; see, e.g.,~\cite[Lemma~2.1]{Alon}.

\begin{lemma}\label[lemma]{lem:finite-grid}
Let $\LL/\F_q$ be a field extension. If
$Q\in\LL[Y_1,\ldots,Y_\nu]$ satisfies $\deg_{Y_i}Q<q$ for every $i$ and
vanishes on $\F_q^\nu$, then $Q=0$.
\end{lemma}

\begin{proof}
Induct on $\nu$. The case $\nu=1$ is the usual root bound: a nonzero
polynomial of degree less than $q$ has fewer than $q$ roots. For
$\nu>1$, write $Q=\sum_{j=0}^{q-1}Q_jY_\nu^j$ with
$Q_j\in\LL[Y_1,\ldots,Y_{\nu-1}]$. For each
$\alpha\in\F_q^{\nu-1}$, the polynomial $Q(\alpha,Y_\nu)$ has degree
less than $q$ and $q$ roots, so it is zero. Thus every $Q_j$ vanishes on
$\F_q^{\nu-1}$, and induction gives $Q_j=0$.
\end{proof}

This is the first place where $q\geq k$ is used. By
\cref{prop:Hall-determinant}(3), every polynomial we
evaluate has degree at most $k-1<q$ in each variable. Restricted to
the pivot space $W=\langle a_1,\ldots,a_k\rangle_q$, the map $\Psi$ is
an isomorphism onto $\F_q^k$, so \cref{lem:finite-grid} will
guarantee that the functions we study do not vanish identically.

\subsection{Digit weights and Frobenius layers}\label{subsec:layers}

For a nonnegative integer $b=\sum_{a\geq0}b_ap^a$, with
$0\leq b_a<p$, the \emph{digit weight} of $b$ is
$w_p(b)=\sum_ab_a$. For a monomial
$Y^{b}=Y_1^{b_1}\cdots Y_k^{b_k}$, put
$w_p(Y^b)=\sum_jw_p(b_j)$. Note that $w_p(b)\leq b$.

The digit weight measures the \emph{additive degree} of a power map in
characteristic $p$. Indeed, Frobenius $\gamma\mapsto\gamma^{p^a}$ is
additive, so if $\psi$ is an additive function, then
\[
 \psi^b=\prod_a\bigl(\psi^{p^a}\bigr)^{b_a}
\]
is a product of $w_p(b)$ additive functions. Put
\[
 a_*=\lfloor\log_p(k-1)\rfloor,\qquad
 \tau_{p,k}=a_*+1,\qquad
 \delta_N=q^{-(N-k+1)/\tau_{p,k}}.
\]
Exponents $b\leq k-1$ only involve the $\tau_{p,k}$ Frobenius layers
$a=0,\ldots,a_*$. Let $\cS$ be the set of functions
$\eta:\F_q^N\to\E$ of the form
\begin{equation}\label{eq:S-direct}
 \eta(z)=\sum_{a=0}^{a_*}f_a(z)^{p^a},
 \qquad f_a\in\cM.
\end{equation}
Every $\eta\in\cS$ is $\F_p$-linear. The set $\cS$ is closed under
addition, because Frobenius is additive, and it is an $\E$-linear
subspace of the space of functions $\F_q^N\to\E$: given
$\lambda\in\E$, choose $\mu_a\in\E$ with $\mu_a^{p^a}=\lambda$ and
replace each $f_a$ by $\mu_af_a$. In particular, every $\psi_j^{p^a}$
with $a\leq a_*$ lies in $\cS$.

\begin{example}\label[example]{ex:layers}
Let $k\geq3$ and consider $g(z)=\psi_1(z)^2$. If $p$ is odd, then
$w_p(2)=2$ and
\[
 \Delta_hg(x)=2\psi_1(x)\psi_1(h)+\psi_1(h)^2,\qquad
 \Delta_{h,h'}g(x)=2\psi_1(h)\psi_1(h').
\]
Two differences produce a nonzero bilinear form whose factors lie in
$\cS$, and a third difference gives $0$. If $p=2$, then $w_2(2)=1$, and
$g=\psi_1^2$ is itself additive: it is the element of $\cS$ with
$f_1=\psi_1$ and $f_0=0$. A single difference already gives the
constant $\psi_1(h)^2$. This is why additive degree is measured by
digit weight rather than by ordinary degree, and why several Frobenius
layers may occur.
\end{example}

The next lemma is the rank-metric replacement for the Schwartz--Zippel
lemma. Part~(1) is a degree-one statement: a nonzero function in $\cS$
takes any given value on an exponentially small fraction of
$\F_q^N$. Part~(2) extends it to sums of products.

\begin{lemma}\label[lemma]{lem:Frobenius-bounds}
Assume $q\geq k$, and let all variables below be independent and
uniform on $\F_q^N$.
\begin{enumerate}
\item Every nonzero $\eta\in\cS$ satisfies
\begin{equation}\label{eq:fibre-bound}
 \Pr_{z}[\eta(z)=c]\leq\delta_N
 \qquad(c\in\E).
\end{equation}
\item Let $s\geq1$. If a nonzero function
$\cT:(\F_q^N)^s\to\E$ has the form
\[
 \cT(h_1,\ldots,h_s)
 =\sum_{\nu=1}^{\nu_0}
  \eta_{\nu,1}(h_1)\cdots\eta_{\nu,s}(h_s),
 \qquad \eta_{\nu,i}\in\cS,
\]
then
\begin{equation}\label{eq:separated-zero}
 \Pr[\cT(h_1,\ldots,h_s)=0]\leq s\delta_N.
\end{equation}
\end{enumerate}
\end{lemma}

\begin{proof}
\emph{Part~(1).} If $\eta$ had a single layer, $\eta=f^{p^a}$ with
$0\ne f\in\cM$, the claim would be immediate: Frobenius is a
bijection, so the fibres of $\eta$ are cosets of $\ker f$, which has
$\F_q$-dimension at most $k-1$ by \eqref{eq:MRD-kernel}. With several
layers, the layers could in principle cancel. We show that they cannot
cancel much, by testing $\eta$ against scalar multiples of its
argument.

After deleting zero layers, write
\[
 \eta(z)=\sum_{a\in J}f_a(z)^{p^a},
\]
where every $f_a\in\cM$ is nonzero and
$\varnothing\ne J\subseteq\{0,\ldots,a_*\}$. Put $t=|J|\leq\tau_{p,k}$
and $\chi=\rk_{\F_p}\eta$.

The functions $\gamma\mapsto\gamma^{p^a}$, $a\in J$, are linearly
independent over $\F_q$ on $\F_q$. Indeed, a nontrivial relation would
give a nonzero polynomial of degree at most $p^{a_*}\leq k-1<q$
vanishing on $\F_q$. This is the second place where $q\geq k$ is used.
Their restrictions to $\F_q^\times$ remain independent, because they
all vanish at zero. We may therefore choose
$\gamma_1,\ldots,\gamma_t\in\F_q^\times$ such that the $t\times t$
matrix
\[
 \Gamma=(\gamma_j^{p^a})_{j\in[t],\,a\in J}
\]
is nonsingular.

Consider the $\F_p$-linear map
\[
 \Theta:\F_q^N\longrightarrow\E^t,\qquad
 \Theta(z)=\bigl(\eta(\gamma_1z),\ldots,\eta(\gamma_tz)\bigr).
\]
Each coordinate of $\Theta$ is $\eta$ composed with the automorphism
$z\mapsto\gamma_jz$ of $\F_q^N$, so it has $\F_p$-rank $\chi$, and
$\rk_{\F_p}\Theta\leq t\chi$. On the other hand, each $f_a$ is
$\F_q$-linear, so $f_a(\gamma_jz)^{p^a}=\gamma_j^{p^a}f_a(z)^{p^a}$.
Hence $\Theta=\Gamma\Phi$, where
\[
 \Phi(z)=\bigl(f_a(z)^{p^a}\bigr)_{a\in J}.
\]
The matrix $\Gamma\in\operatorname{GL}_t(\F_q)$ acts as an
$\F_p$-linear automorphism of $\E^t$, so
$\rk_{\F_p}\Theta=\rk_{\F_p}\Phi$. Fix $a\in J$. The $a$-th
coordinate of $\Phi$, followed by the inverse of Frobenius, is $f_a$, so
\[
 \rk_{\F_p}\Phi\geq\rk_{\F_p}f_a
 =e\,\rk_{\F_q}f_a\geq e(N-k+1),
\]
by \eqref{eq:MRD-kernel}. Combining the two estimates,
$t\chi\geq e(N-k+1)$.

Every nonempty fibre of the $\F_p$-linear map $\eta$ is a coset of its
kernel, and therefore has density
\[
 p^{-\chi}
 \leq p^{-e(N-k+1)/t}
 =q^{-(N-k+1)/t}
 \leq q^{-(N-k+1)/\tau_{p,k}}=\delta_N.
\]

\emph{Part~(2).} We induct on $s$. If $s=1$, then $\cT$ is a nonzero
element of $\cS$, and part~(1) with $c=0$ applies. Suppose $s>1$.
Since $\cT$ is nonzero, choose $z_*\in\F_q^N$ such that
\[
 \cT_*(h_1,\ldots,h_{s-1})
 =\cT(h_1,\ldots,h_{s-1},z_*)
\]
is not identically zero. It has the same separated form with $s-1$
variables: the scalars $\eta_{\nu,s}(z_*)$ can be absorbed into one of
the remaining factors, because $\cS$ is $\E$-linear.

For fixed $h=(h_1,\ldots,h_{s-1})$, the function
$\eta_h(u)=\cT(h_1,\ldots,h_{s-1},u)$ is an $\E$-linear combination of
the $\eta_{\nu,s}$, so it belongs to $\cS$. Split according to whether
$\eta_h$ is identically zero. If it is, then in particular
$\cT_*(h)=\eta_h(z_*)=0$, and by induction this happens with probability
at most $(s-1)\delta_N$. If it is not, part~(1) gives
$\Pr_{h_s}[\eta_h(h_s)=0]\leq\delta_N$. Hence
$\Pr[\cT=0]\leq(s-1)\delta_N+\delta_N=s\delta_N$.
\end{proof}

\subsection{Polarization for one random column}\label{subsec:polarization}

We now study a single function of the form $Q(\Psi(x))$, where $Q$ is a
polynomial in $k$ variables of total degree at most $k-1$. This is
exactly what the {pattern determinant} becomes when all but one block of
variables are fixed. The coefficients of $Q$ may lie in $\E$, since the
fixed blocks are specialized to elements of $\E^k$.

\begin{lemma}[Polarization]\label[lemma]{lem:polarization}
Assume $q\geq k$. Let $0\ne Q\in\E[Y_1,\ldots,Y_k]$ have total degree
at most $k-1$, and put
\[
 g:\F_q^N\longrightarrow\E,\qquad g(x)=Q(\Psi(x)).
\]
Let $s$ be the largest digit weight of a monomial occurring in $Q$, so
that $0\leq s\leq k-1$. If $s=0$, then $g$ is a nonzero constant. If
$s\geq1$, then:
\begin{enumerate}
\item all $(s+1)$-fold differences of $g$ vanish;
\item the $s$-fold difference does not depend on the base point: for all
$x,h_1,\ldots,h_s\in\F_q^N$,
\begin{equation}\label{eq:top-derivative}
 \Delta_{h_1,\ldots,h_s}g(x)=\cT(h_1,\ldots,h_s),
 \qquad
 \cT(h_1,\ldots,h_s)=\Delta_{h_1,\ldots,h_s}g(0);
\end{equation}
\item $\cT$ is a nonzero symmetric $\F_p$-multilinear function on
$(\F_q^N)^s$, with a separated representation
\begin{equation}\label{eq:separated-representation}
 \cT(h_1,\ldots,h_s)
 =\sum_{\nu=1}^{\nu_0}
   \eta_{\nu,1}(h_1)\cdots\eta_{\nu,s}(h_s),
 \qquad \eta_{\nu,i}\in\cS.
\end{equation}
\end{enumerate}
\end{lemma}

\begin{proof}
The proof has two halves. First, we show that $s$ differences are needed to kill $g$, by looking at $g$ on the pivot space, where $\Psi$ takes values in the grid $\F_q^k$. Second, we show that $s+1$ differences suffice, and identify the result, by writing $g$ on all of $\F_q^N$ as a combination of products of at most $s$ functions in $\cS$.\\
Since $Q$ has total degree at most $k-1<q$, every exponent is less than $q$, and every monomial $Y^b$ of $Q$ has $w_p(Y^b)\leq k-1$. If $s=0$, the only monomial of $Q$ is the constant one, because $w_p(b)=0$ forces $b=0$; so $g$ is a nonzero constant. Assume $s\geq1$.

\emph{Step 1: $Q$ on the grid has additive degree exactly $s$.}
Consider the $\E$-vector space of functions $\F_q^k\to\E$. Choose an
$\F_p$-basis $\beta_1,\ldots,\beta_e$ of $\F_q$ and write each point of
the grid in prime coordinates,
\[
 y_i=\sum_{\mu=1}^ey_{i,\mu}\beta_\mu,
 \qquad y_{i,\mu}\in\F_p.
\]
Compare two families of functions on the grid:
\begin{itemize}
\item reduced monomials $y^b$, with $0\leq b_i<q$, of digit weight at
most $t$;
\item reduced prime-coordinate monomials
$\prod y_{i,\mu}^{\alpha_{i,\mu}}$, with $0\leq\alpha_{i,\mu}<p$, of
total degree at most $t$.
\end{itemize}
Both families consist of linearly independent functions: the first by
\cref{lem:finite-grid}, the second by the same lemma over $\F_p$.
Both are indexed by $k\times e$ arrays of digits in $\{0,\ldots,p-1\}$
with sum at most $t$, so they have the same size. Finally, if
$b=\sum_{a=0}^{e-1}b_ap^a$, then, as functions on the grid,
\[
 y_i^b
 =\prod_{a=0}^{e-1}\bigl(y_i^{p^a}\bigr)^{b_a}
 =\prod_{a=0}^{e-1}
  \Bigl(\sum_{\mu=1}^e\beta_\mu^{p^a}y_{i,\mu}\Bigr)^{b_a},
\]
because $y_{i,\mu}^{p}=y_{i,\mu}$. So a monomial of digit weight $t$ is
a product of $t$ linear forms in the prime coordinates, and lies in the
span of the second family. Since the two families have the same size
and are independent, they span the same space. Hence the space of
functions of digit-weight degree at most $t$ coincides with the space
of functions of prime-coordinate degree at most $t$.

By \cref{lem:finite-grid}, $Q$ is the unique reduced polynomial
representing its grid function, so this function has digit-weight
degree exactly $s$. By the previous paragraph, its prime-coordinate
representative has total degree exactly $s$.

\emph{Step 2: a nonzero $s$-fold difference.} Choose a monomial
$c\,y^{\boldsymbol\alpha}$ of degree $s$ in the prime-coordinate
representative of $Q$. Apply the difference in the direction of the
coordinate vector $\varepsilon_{i,\mu}$ exactly $\alpha_{i,\mu}$ times,
for all $(i,\mu)$, and evaluate at $0$. A difference in direction
$\varepsilon_{i,\mu}$ lowers the degree in $y_{i,\mu}$ by one and does
not affect the other coordinates. So every other monomial of degree at
most $s$ is killed, while the chosen one contributes
\[
 c\prod_{i,\mu}\alpha_{i,\mu}!\ne0,
\]
because every $\alpha_{i,\mu}<p$. Hence $Q$ has a nonzero $s$-fold
difference on the grid.

Now $\Psi|_W:W\to\F_q^k$ is an $\F_q$-linear isomorphism, and
$\Delta_h(Q\circ\Psi)=(\Delta_{\Psi(h)}Q)\circ\Psi$. Pulling the
directions back to $W$ gives $h_1,\ldots,h_s\in W$ with
$\Delta_{h_1,\ldots,h_s}g(0)\ne0$. Thus $\cT$ is not identically zero.

\emph{Step 3: the structure of $g$ on all of $\F_q^N$.} Write
$Q=\sum_bc_bY^b$ with $c_b\in\E$. Then
\[
 g(x)=\sum_bc_b\prod_{j=1}^k\psi_j(x)^{b_j},
 \qquad
 \psi_j(x)^{b_j}
 =\prod_{a=0}^{a_*}\bigl(\psi_j(x)^{p^a}\bigr)^{b_{j,a}},
\]
where $b_j=\sum_ab_{j,a}p^a$; only layers $a\leq a_*$ occur because
$b_j\leq k-1$. Each factor $\psi_j^{p^a}$ lies in $\cS$. Therefore the
monomial $c_bY^b$ contributes a product of exactly $w_p(Y^b)\leq s$
additive functions in $\cS$.

For additive functions $\eta_1,\ldots,\eta_t$, an $s$-fold difference
of $\eta_1\cdots\eta_t$ vanishes if $t<s$, and
\[
 \Delta_{h_1,\ldots,h_s}(\eta_1\cdots\eta_s)(x)
 =\sum_{\sigma\in S_s}\prod_{i=1}^s\eta_{\sigma(i)}(h_i)
\]
for every base point $x$. Both statements follow by induction on $s$
from $\Delta_h(\eta F)(x)=\eta(h)F(x+h)+\eta(x)\Delta_hF(x)$. Applying
them to every monomial of $g$ proves~(1) and~(2), and shows that $\cT$
is a sum of products $\eta_{\sigma(1)}(h_1)\cdots\eta_{\sigma(s)}(h_s)$
with scalar coefficients $c_b$. Absorbing each coefficient into one
factor, using the $\E$-linearity of $\cS$, gives
\eqref{eq:separated-representation}. Each term is additive in every
$h_i$, and the whole expression is symmetric, so $\cT$ is a symmetric
$\F_p$-multilinear function.
\end{proof}

\subsection{Additive cubes}\label{subsec:cubes}

\cref{lem:polarization} tells us that the top difference of $g$
is a multilinear form $\cT$, and \cref{lem:Frobenius-bounds}
bounds the probability that $\cT$ vanishes. The following lemma
transfers this bound back to $g$. The idea: if $g$ vanished on a large
set, that set would contain many additive cubes, and $\cT$ would vanish
at all their directions. This is the Cauchy--Schwarz argument
behind the Gowers uniformity norms~\cite{Gowers}.

\begin{lemma}\label[lemma]{lem:additive-cube}
Let $U$ be a finite $\F_p$-vector space and let $g:U\to\E$. Suppose
that, for some $s\geq1$ and some $\cT:U^s\to\E$,
\[
 \Delta_{h_1,\ldots,h_s}g(x)=\cT(h_1,\ldots,h_s)
\]
for all $x,h_1,\ldots,h_s\in U$. Then
\begin{equation}\label{eq:cube-transfer}
 \Pr_x[g(x)=0]^{2^s}\leq\Pr_{h_1,\ldots,h_s}[\cT(h_1,\ldots,h_s)=0],
\end{equation}
where all variables are independent and uniform on $U$.
\end{lemma}

\begin{proof}
Let $\cB=\{x\in U:g(x)=0\}$ and $\alpha=|\cB|/|U|$. For $j\geq0$, let
\[
 \mathcal Q_j
 =\frac{1}{|U|^{j+1}}\sum_{x,h_1,\ldots,h_j\in U}\
  \prod_{\omega\in\{0,1\}^j}
  1_{\cB}\Bigl(x+\sum_{i=1}^j\omega_ih_i\Bigr)
\]
be the density of additive $j$-cubes contained in $\cB$. Thus
$\mathcal Q_0=\alpha$. Fix $h_1,\ldots,h_{j-1}$ and let
\[
 \rho(x)=\prod_{\omega\in\{0,1\}^{j-1}}
 1_{\cB}\Bigl(x+\sum_{i=1}^{j-1}\omega_ih_i\Bigr)
\]
be the indicator that the $(j-1)$-cube based at $x$ lies in $\cB$. A
$j$-cube based at $x$ with last direction $h_j$ lies in $\cB$ exactly
when $\rho(x)\rho(x+h_j)=1$. Substituting $y=x+h_j$,
\[
 \frac{1}{|U|^2}\sum_{x,h_j}\rho(x)\rho(x+h_j)
 =\Bigl(\frac{1}{|U|}\sum_x\rho(x)\Bigr)^2.
\]
Averaging over $h_1,\ldots,h_{j-1}$ and applying the Cauchy--Schwarz
inequality gives $\mathcal Q_{j-1}^2\leq\mathcal Q_j$. Iterating,
$\alpha^{2^s}\leq\mathcal Q_s$.

If an additive $s$-cube lies in $\cB$, the alternating sum of $g$ over
its vertices is zero. This sum is
$\Delta_{h_1,\ldots,h_s}g(x)=\cT(h_1,\ldots,h_s)$. Hence
$\mathcal Q_s\leq\Pr[\cT=0]$, which proves \eqref{eq:cube-transfer}.
\end{proof}

\subsection{One random column}\label{subsec:one-column}

\begin{proposition}\label[proposition]{prop:one-column}
Assume $q\geq k$. Let $0\ne Q\in\E[Y_1,\ldots,Y_k]$ have total degree
at most $k-1$, and let $x$ be uniform on $\F_q^N$. Then
\begin{equation}\label{eq:one-column}
 \Pr\bigl[Q(\Psi(x))=0\bigr]
 \leq 2^{1/4}\,\delta_N^{1/2^{k-1}}
 =2^{1/4}\,q^{-(N-k+1)/(\tau_{p,k}2^{k-1})}.
\end{equation}
\end{proposition}

\begin{proof}
Let $g=Q\circ\Psi$ and let $s$ be as in \cref{lem:polarization}.
If $s=0$, then $g$ is a nonzero constant and the probability is $0$.
If $1\leq s\leq k-1$, \cref{lem:polarization,lem:additive-cube,lem:Frobenius-bounds} give
\[
 \Pr[g(x)=0]\leq\Pr[\cT=0]^{1/2^s}\leq(s\delta_N)^{1/2^s}
 =s^{1/2^s}\,\delta_N^{1/2^s}.
\]
Now $s^{1/2^s}\leq2^{1/4}$ for every $s\geq1$, with equality at $s=2$,
and $\delta_N^{1/2^s}\leq\delta_N^{1/2^{k-1}}$ because $\delta_N\leq1$
and $s\leq k-1$.
\end{proof}

\subsection{Revealing the columns one at a time}
\label{subsec:all-columns}

We now handle all $r$ random columns. The argument is the usual
induction behind the Schwartz--Zippel lemma. Write the polynomial as a
polynomial in the last block, with coefficients in the earlier blocks.
Either a chosen coefficient vanishes at the earlier columns, which is
unlikely by induction, or the last column faces a nonzero polynomial
in one block, which is unlikely by \cref{prop:one-column}.
Since only one block is random at each step, the loss $2^{k-1}$ does
not accumulate over the blocks.

\begin{proposition}\label[proposition]{prop:several-columns}
Assume $q\geq k$, and let $t\geq1$. Let $P$ be a nonzero polynomial
in $t$ blocks $X^{(1)},\ldots,X^{(t)}$ of $k$ variables each, with
coefficients in $\E$ and of total degree at most $k-1$ in the variables
of each block. If $x_1,\ldots,x_t$ are independent and uniform on
$\F_q^N$, then
\begin{equation}\label{eq:several-columns}
 \Pr\bigl[P(\Psi(x_1),\ldots,\Psi(x_t))=0\bigr]
 \leq t\cdot2^{1/4}\,\delta_N^{1/2^{k-1}}.
\end{equation}
\end{proposition}

\begin{proof}
We induct on $t$. For $t=1$ this is \cref{prop:one-column}.
Let $t\geq2$ and write
\[
 P=\sum_{\boldsymbol b}P_{\boldsymbol b}(X^{(1)},\ldots,X^{(t-1)})\,
 \bigl(X^{(t)}\bigr)^{\boldsymbol b},
\]
where $\boldsymbol b$ runs over exponent vectors of total degree at most
$k-1$. Since $P\ne0$, some coefficient $P_{\boldsymbol b_0}$ is a
nonzero polynomial. It has total degree at most $k-1$ in each of the
blocks $X^{(1)},\ldots,X^{(t-1)}$. Let $\cE_0$ be the event that
$P_{\boldsymbol b_0}(\Psi(x_1),\ldots,\Psi(x_{t-1}))=0$. By induction,
\[
 \Pr[\cE_0]\leq(t-1)\cdot2^{1/4}\,\delta_N^{1/2^{k-1}}.
\]
Fix $x_1,\ldots,x_{t-1}$ outside $\cE_0$. Then
\[
 Q(Y)=\sum_{\boldsymbol b}
 P_{\boldsymbol b}(\Psi(x_1),\ldots,\Psi(x_{t-1}))\,Y^{\boldsymbol b}
 \in\E[Y_1,\ldots,Y_k]
\]
is nonzero, because its coefficient of $Y^{\boldsymbol b_0}$ is
nonzero, and it has total degree at most $k-1$. Since $x_t$ is
independent of $x_1,\ldots,x_{t-1}$, \cref{prop:one-column}
gives $\Pr_{x_t}[Q(\Psi(x_t))=0]\leq2^{1/4}\delta_N^{1/2^{k-1}}$.
Adding the two contributions proves \eqref{eq:several-columns}.
\end{proof}

\begin{proof}[Proof of \cref{thm:SZ-MRD}]
Since $\cC$ is MRD, any $k$ linearly independent
$a_1,\ldots,a_k\in\F_q^N$ give an invertible matrix
$T_0=G[a_1\mid\cdots\mid a_k]\in\F_{q^m}^{k\times k}$
(\cref{lem:basic-MRD}(2)), and $\Psi=T_0^{-1}G$ is the map of
\cref{lem:systematic-normalization} for these pivots: its coordinates
form a basis of $\cM(\cC)$ and $\Psi(a_j)=e_j$. Then
$Gx=T_0\Psi(x)$, so
\[
 P(Gx_1,\ldots,Gx_t)=\widetilde P(\Psi(x_1),\ldots,\Psi(x_t)),
\]
where $\widetilde P(Y^{(1)},\ldots,Y^{(t)})
=P(T_0Y^{(1)},\ldots,T_0Y^{(t)})$.
An invertible linear substitution in each block preserves the total
degree in that block and does not make a nonzero polynomial zero.
\Cref{prop:several-columns} applied to $\widetilde P$ gives the claim.
\end{proof}

\begin{remark}\label[remark]{rem:SZ-general}
The proof of \cref{thm:SZ-MRD} uses the MRD property in two places
only: to find independent $a_1,\ldots,a_k\in\F_q^N$ for which
$G[a_1\mid\cdots\mid a_k]$ is invertible, and through the bound
$\rk_qf\geq N-k+1$ for $0\neq f\in\cM(\cC)$ in the proof of
\cref{lem:Frobenius-bounds}(1). It uses $q\geq k$ only through the
inequality $k-1<q$ between the degree and the size of the base field:
in \cref{lem:finite-grid}, in \cref{lem:polarization}, and for the
independence of the maps $\gamma\mapsto\gamma^{p^a}$ in the proof of
\cref{lem:Frobenius-bounds}(1). The same proof therefore gives the
following statement. Let $\cC\leq\F_{q^m}^N$ be an $[N,k]_{q^m/q}$ code
with minimum rank distance $d$ and generator matrix $G$, and let
$1\leq D\leq q-1$. If $P$ is a nonzero polynomial with coefficients in
$\F_{q^m}$ in $t$ blocks of $k$ variables each, of total degree at most
$D$ in the variables of each block, and $x_1,\ldots,x_t$ are
independent and uniform on $\F_q^N$, then
\[
 \Pr\bigl[P(Gx_1,\ldots,Gx_t)=0\bigr]
 \leq t\cdot2^{1/4}\,q^{-d/(\tau_{p,D+1}2^{D})},
 \qquad
 \tau_{p,D+1}=1+\lfloor\log_pD\rfloor .
\]
As pivots one takes the standard basis vectors corresponding to $k$
columns of $G$ that are linearly independent over $\F_{q^m}$; they
exist because $G$ has rank $k$. The Frobenius layers are now
$a=0,\ldots,\lfloor\log_pD\rfloor$, and $s\leq D$ in
\cref{lem:polarization}. \Cref{thm:SZ-MRD} is the case $D=k-1$,
$d=N-k+1$. For $D=1$ and $P(Y)=\xi Y$, the event $\xi Gx=0$ has
probability $q^{-\wt_R(\xi G)}$, which is $q^{-d}$ when $\xi G$ has
minimum weight. Thus the minimum rank distance is the right parameter,
up to the constant factor in the exponent.
\end{remark}

\begin{remark}\label[remark]{rem:SZ-sharp}
Let $k\geq2$, let $\beta_1,\ldots,\beta_m$ be an $\F_q$-basis of
$\F_{q^m}$, and let $G\in\F_{q^m}^{k\times m}$ have entries
$G_{ij}=\beta_j^{q^{i-1}}$. Then $G$ generates the full-length Gabidulin
code $\Gab_{m,k}(\beta)$ of \cref{subsec:gabidulin}, an
$[m,k,m-k+1]_{q^m/q}$ MRD code. For $x\in\F_q^m$ put
$z=\sum_jx_j\beta_j$. Since $x_j^q=x_j$,
\[
 Gx=\bigl(z,z^q,\ldots,z^{q^{k-1}}\bigr)^T,
\]
so the nonzero polynomial $P(Y)=Y_1^q-Y_2$, of total degree $q$,
vanishes at every point of the $q$-system $\{Gx:x\in\F_q^m\}$. Two
consequences follow.
\begin{enumerate}
\item If $q\leq k-1$, then $P$ has total degree at most $k-1$, and
$\Pr[P(Gx)=0]=1$. Hence the hypothesis $q\geq k$ cannot be removed
from \cref{thm:SZ-MRD}.
\item In \cref{rem:SZ-general}, the condition $D\leq q-1$ cannot be
relaxed to $D=q$.
\end{enumerate}
The example concerns the anti-concentration step, not \cref{thm:main}:
for Gabidulin codes with random evaluation points and $m$ large enough,
the GM--MRD theorem of~\cite{GXYZ} holds whenever $q\geq k-1$. When
$q=k-1$, the {pattern determinant} may have degree $q$ in a block
(\cref{prop:Hall-determinant}(3)), and the example shows that a degree
bound alone no longer gives anti-concentration on the $q$-system.
\end{remark}

\begin{corollary}\label[corollary]{cor:fixed-pattern}
Assume $q\geq k$. Fix independent pivots $a_1,\ldots,a_k\in\F_q^N$, let
$x_1,\ldots,x_r$ be independent and uniform on $\F_q^N$, and let $\cV$
be a maximal generic kernel pattern. Then
\begin{equation}\label{eq:fixed-pattern}
 \Pr\bigl[R_{\cV}(\Psi(x_1),\ldots,\Psi(x_r))=0\bigr]
 \leq r\cdot2^{1/4}\,q^{-(N-k+1)/(\tau_{p,k}2^{k-1})}.
\end{equation}
\end{corollary}

\begin{proof}
By \cref{prop:Hall-determinant}(2) and~(3), $R_{\cV}$ is a
nonzero polynomial with coefficients in $\F_q\subseteq\E$, of total
degree at most $k-1$ in each of its $r$ blocks. Apply
\cref{prop:several-columns} with $t=r$.
\end{proof}

\subsection{\texorpdfstring{Proof of \cref{thm:main}}{Proof of the main theorem}}\label{subsec:proof-main}

\begin{proof}[Proof of \cref{thm:main}]
It is convenient to sample a matrix that may be singular and condition
afterwards. Let $\widetilde A$ be uniform on $\F_q^{N\times n}$, with
columns
\[
 a_1,\ldots,a_k,x_1,\ldots,x_r.
\]
Let $\cE_{\mathrm{piv}}$ be the event that the first $k$ columns are
independent, and $\cE_{\mathrm{full}}$ the event that all $n$ columns
are independent. Conditional on $\cE_{\mathrm{full}}$, the matrix
$\widetilde A$ is uniform on $\cA_{N,n}$, which is the distribution in
the theorem.

\emph{Step 1: failure forces a {pattern determinant} to vanish.} Let
$\Max_{q,k,n}$ be the finite set of maximal generic kernel patterns in
$\F_q^n$. On $\cE_{\mathrm{piv}}$, form $\Psi$ with the pivots
$a_1,\ldots,a_k$ as in \cref{lem:systematic-normalization}, and
let $\cZ$ be the event that
$R_{\cV}(\Psi(x_1),\ldots,\Psi(x_r))=0$ for some
$\cV\in\Max_{q,k,n}$. Suppose $\cE_{\mathrm{full}}$ holds and
$\cC\widetilde A$ is not $\GKP_q(k)$. By \cref{lem:basic-MRD}(3),
$\cC\widetilde A$ is MRD, so some generic pattern is not attained. Its
maximal enlargement from \cref{thm:external}(1) is not attained
either, since an attaining basis for the enlargement would attain the
original pattern. By \cref{lem:systematic-normalization},
$\cC\widetilde A=\rowsp[I_k\mid\Psi(x_1)\mid\cdots\mid\Psi(x_r)]$, and
\cref{prop:Hall-determinant}(1) shows that the corresponding
{pattern determinant} vanishes. Therefore
\[
 \{\cC\widetilde A\text{ is not }\GKP_q(k)\}\cap\cE_{\mathrm{full}}
 \subseteq\cZ\cap\cE_{\mathrm{piv}}.
\]

\emph{Step 2: the union bound.} Conditional on fixed values of
$a_1,\ldots,a_k$ in $\cE_{\mathrm{piv}}$, the columns
$x_1,\ldots,x_r$ are still independent and uniform on $\F_q^N$.
\cref{cor:fixed-pattern} and a union bound over
$\Max_{q,k,n}$, uniform in the pivots and in $\cC$, give
\begin{equation}\label{eq:union-bound}
 \Pr[\cZ\mid\cE_{\mathrm{piv}}]
 \leq 2^{1/4}\,r\,|\Max_{q,k,n}|\,
 q^{-(N-k+1)/(\tau_{p,k}2^{k-1})}.
\end{equation}

\emph{Step 3: removing the conditioning.} Choosing the columns one at a
time,
\[
 \Pr(\cE_{\mathrm{full}})=\prod_{i=0}^{n-1}(1-q^{i-N})
 \geq c_{q,n}:=\prod_{j=1}^n(1-q^{-j})>0.
\]
Hence
\[
 \begin{aligned}
 \Pr[\cC\widetilde A\text{ is not }\GKP_q(k)\mid\cE_{\mathrm{full}}]
 &\leq\frac{\Pr(\cZ\cap\cE_{\mathrm{piv}})}{\Pr(\cE_{\mathrm{full}})}
 \leq\frac{\Pr(\cZ\mid\cE_{\mathrm{piv}})}{c_{q,n}}\\
 &\leq C_{q,k,n}\,q^{-(N-k+1)/(\tau_{p,k}2^{k-1})},
 \end{aligned}
\]
with
\[
 C_{q,k,n}=\frac{2^{1/4}\,(n-k)\,|\Max_{q,k,n}|}{c_{q,n}}.
\]
This is \eqref{eq:main-bound}.

\emph{Step 4: the size of the constant.} A maximal pattern is a
$k$-tuple of $(k-1)$-dimensional subspaces of $\F_q^n$, so
$|\Max_{q,k,n}|\leq\binom{n}{k-1}_q^k$. For the Gaussian binomial,
\[
 \binom{n}{d}_q
 =\prod_{i=0}^{d-1}\frac{q^{n-i}-1}{q^{d-i}-1}
 \leq\frac{q^{d(n-d)}}{\prod_{j=1}^{d}(1-q^{-j})},
\]
since each factor is at most $q^{n-d}/(1-q^{-(d-i)})$. Moreover, for
every $q\geq2$ and every $n$,
\[
 \prod_{j=1}^{n}(1-q^{-j})
 \geq\prod_{j=1}^{\infty}(1-2^{-j})
 \geq\frac12\cdot\frac34\cdot\frac78
  \Bigl(1-\sum_{j\geq4}2^{-j}\Bigr)
 =\frac{147}{512}>\frac14.
\]
Thus $\binom{n}{k-1}_q<4q^{(k-1)(n-k+1)}$ and $c_{q,n}>1/4$, so
\[
 C_{q,k,n}<2^{1/4}\cdot4\cdot(n-k)\cdot4^k\,q^{k(k-1)(n-k+1)}
 \leq4^{k+2}(n-k)\,q^{k(k-1)(n-k+1)},
\]
which is \eqref{eq:constant}.

\emph{Step 5: all orders.} Every kernel pattern has order at most $k$,
so $\GKP_q(k)$ implies $\GKP_q(\ell)$ for all $\ell\geq1$.
\cref{thm:external}(2) gives the equivalent $\MRD_q(\ell)$
statements.
\end{proof}

\begin{remark}\label[remark]{rem:scope}
\emph{The case $k=2$.} For $k=2$ the conclusion of
\cref{thm:main} holds with probability one. Let
$\cV=(V_1,V_2)$ be a maximal generic pattern and let $D$ be any
$[n,2,n-1]_{\E/q}$ MRD code, {and set $H_i=V_i^\perp$ and
$\Lambda_i=D\cap(H_i)_{\E}$. By \cref{lem:basic-MRD}(4), each
$\Lambda_i$ is a line consisting of codewords annihilating $V_i$.} Genericity
forces $V_1\cap V_2=0$, so $H_1\cap H_2=(V_1+V_2)^\perp$ has dimension
$n-2=r$. Since $(H_1)_{\E}\cap(H_2)_{\E}=(H_1\cap H_2)_{\E}$,
\cref{lem:basic-MRD}(4) with $t=r$ gives
$\Lambda_1\cap\Lambda_2=0$. The two lines are therefore independent,
and $D$ attains $\cV$. By \cref{thm:external}(1), every MRD
code of dimension $2$ is $\GKP_q(2)$. The content of
\cref{thm:main} therefore begins at $k=3$.

\emph{The hypothesis $m\geq N$.} It is not used in the proof, but it
is forced by the existence of $\cC$. If $m<N$, Delsarte's
bound~\cite{Delsarte}, applied to $\cC$ viewed as a set of $q^{mk}$
matrices in $\F_q^{m\times N}$ with minimum rank distance $N-k+1$, gives
$mk\leq N(m-N+k)$, that is, $(N-k)(N-m)\leq0$. This is impossible
because $k<n\leq N$.

\emph{The exponent.} The factor $2^{k-1}$ in \eqref{eq:main-bound}
comes from the Cauchy--Schwarz argument of
\cref{lem:additive-cube}, applied to one block at a time; the
factor $\tau_{p,k}$ comes from the Frobenius layers in
\cref{lem:Frobenius-bounds}. Neither depends on $n$. The
dependence on $n$ is confined to the union bound over $\Max_{q,k,n}$,
which costs the factor $q^{k(k-1)(n-k+1)}$ in \eqref{eq:constant}. As
a consequence, \eqref{eq:main-bound} is nontrivial as soon as
$N-k+1$ exceeds a constant multiple of $\tau_{p,k}2^{k-1}k^2n$.
\end{remark}

\subsection{Gabidulin codes with random evaluation points}
\label{subsec:gabidulin}

Let $\mathcal L_{k}$ be the $\F_{q^m}$-space of $q$-linearized polynomials
$f=\sum_{i=0}^{k-1}f_iX^{q^i}$, $f_i\in\F_{q^m}$. For
$\F_q$-linearly independent $\alpha_1,\ldots,\alpha_n\in\F_{q^m}$, with
$k\leq n\leq m$, the Gabidulin code
\[
 \Gab_{n,k}(\alpha)=\{(f(\alpha_1),\ldots,f(\alpha_n)):f\in\mathcal L_k\}
\]
is an $[n,k,n-k+1]_{q^m/q}$ MRD code~\cite{Delsarte,Gabidulin}.

\begin{corollary}\label[corollary]{cor:gabidulin}
Let $q=p^e\geq k$ and $2\leq k<n\leq m$, and let
$\alpha=(\alpha_1,\ldots,\alpha_n)$ be uniformly distributed among the
$\F_q$-linearly independent $n$-tuples in $\F_{q^m}^n$. Then
\[
 \Pr\bigl[\Gab_{n,k}(\alpha)\text{ is not }\GKP_q(k)\bigr]
 \leq C_{q,k,n}\,q^{-(m-k+1)/(\tau_{p,k}2^{k-1})},
\]
with $C_{q,k,n}$ as in \cref{thm:main}.
\end{corollary}

\begin{proof}
Let $\beta=(\beta_1,\ldots,\beta_m)$ be an $\F_q$-basis of $\F_{q^m}$,
and let $\cC=\Gab_{m,k}(\beta)$ be the full-length Gabidulin code, so
that $N=m$. For $A\in\cA_{m,n}$ put $\alpha=\beta A$, that is,
$\alpha_j=\sum_i A_{ij}\beta_i$. The map $z\mapsto\beta z$ is an
$\F_q$-linear isomorphism $\F_q^m\to\F_{q^m}$, so $A\mapsto\beta A$ is a
bijection from $\cA_{m,n}$ onto the set of $\F_q$-independent
$n$-tuples, and it carries the uniform distribution to the uniform
distribution. Every $f\in\mathcal L_k$ is $\F_q$-linear, so
\[
 \bigl(f(\beta_1),\ldots,f(\beta_m)\bigr)A
 =\Bigl(f\Bigl(\sum_iA_{i1}\beta_i\Bigr),\ldots,
        f\Bigl(\sum_iA_{in}\beta_i\Bigr)\Bigr)
 =\bigl(f(\alpha_1),\ldots,f(\alpha_n)\bigr).
\]
Hence $\cC A=\Gab_{n,k}(\beta A)$, and \cref{thm:main} with
$N=m$ gives the claim.
\end{proof}

\begin{remark}\label[remark]{rem:gabidulin-comparison}
\Cref{cor:gabidulin} should be compared with the finite-field GM--MRD
theorem of Guo, Xing, Yuan and Zhang~\cite[Theorem~1.18]{GXYZ}. For
$\GKP_q(\ell)$ with $\ell\geq k$, their failure probability is at most
$3kq^{nk^2+k-m}$, and the corrected version requires $q\geq k-1$. Both
bounds become small once $m$ is linear in $n$: theirs for $m$ larger
than about $nk^2$, ours (by \eqref{eq:constant}) for $m$ larger than
about $\tau_{p,k}2^{k-1}k^2n$. Their estimate is therefore
quantitatively stronger, and holds for $q=k-1$. The point of
\cref{cor:gabidulin} is the route: its proof never uses the
linearized-polynomial structure of $\Gab_{m,k}(\beta)$, only its
minimum distance.
\end{remark}

\section{List decoding}\label{sec:list-decoding}

The higher-order conclusion of \cref{thm:main} has an immediate
list-decoding consequence after duality. We first recall the relevant
notions. An $[n,k']_{\E/q}$ code $D'$ is $(\rho,L)$
\emph{average-radius list decodable} in the rank metric if, for every
$y\in\E^n$ and every $L+1$ distinct codewords $c_0,\ldots,c_L\in D'$,
\[
 \frac{1}{L+1}\sum_{i=0}^L d_R(y,c_i)>\rho n,
 \qquad d_R(x,y)=\wt_R(x-y).
\]
In words: no word $y$ has $L+1$ codewords whose \emph{average} rank
distance from $y$ is at most $\rho n$. This implies ordinary list
decodability, where one asks that no $L+1$ codewords lie in a ball of
radius $\rho n$. The generalized Singleton bound states that such a
code satisfies
\[
 \rho\leq \frac{L}{L+1}\left(1-\frac{k'}{n}\right).
\]
For $L=1$ this is the unique-decoding radius $(1-k'/n)/2$, and as
$L\to\infty$ it approaches the capacity $1-k'/n$.

The higher-order duality theorem of Guo, Xing, Yuan and Zhang says that
an $[n,k]_{\E/q}$ code $B$ is $\MRD_q(L+1)$ if and only if its
Euclidean dual $B^\perp$, an $[n,n-k]_{\E/q}$ code, meets this bound
(with $k'=n-k$) for every list size $1\leq j\leq
L$~\cite[Theorem~1.14]{GXYZ}. This theorem holds for every $q$. The
hypothesis $q\geq n-k-1$ in the corrected version of~\cite{GXYZ}
enters only through the GM--MRD theorem for Gabidulin codes, which we
do not use. Since $1-(n-k)/n=k/n$, the duality theorem means that
$B^\perp$ is
\[
 \left(\frac{j}{j+1}\frac{k}{n},j\right)
\]
average-radius list decodable for every such $j$.

\begin{corollary}\label[corollary]{cor:list-decoding}
Under the hypotheses of \cref{thm:main}, put $D=\cC A$. With
probability at least
\[
 1-C_{q,k,n}\,q^{-(N-k+1)/(\tau_{p,k}2^{k-1})},
\]
the dual code $D^\perp$, of dimension $n-k$, is
\[
 \left(\frac{L}{L+1}\frac{k}{n},L\right)
\]
average-radius list decodable for every integer $L\geq1$. Thus it
attains the generalized Singleton bound simultaneously for all list
sizes.

If $0<\varepsilon<k/n$ and $L=\lceil k/(n\varepsilon)\rceil-1$, then
$D^\perp$ is ordinarily $(k/n-\varepsilon,L)$ list decodable.
\end{corollary}

\begin{proof}
On the event of \cref{thm:main}, $D$ is $\MRD_q(\ell)$ for every
$\ell\geq1$. Apply higher-order duality with $B=D$ and $\ell=L+1$. The
same event works for every $L$, so the failure probability does not
depend on $L$. For the last statement, $L\geq1$ because
$k/(n\varepsilon)>1$, and
\[
 \frac{L}{L+1}\frac{k}{n}
 =\frac{k}{n}-\frac{k}{n(L+1)}
 \geq\frac{k}{n}-\varepsilon,
\]
since $L+1\geq k/(n\varepsilon)$. Average-radius list decodability
implies ordinary list decodability.
\end{proof}

This is a combinatorial guarantee for the Euclidean dual of the
punctured code; it does not provide a decoding algorithm. For
fixed $k$, the dual has rate $1-k/n$, which tends to one when $n$
grows. \Cref{cor:list-decoding} also holds when $k/n$ is fixed, but
then $q\geq k$ grows linearly with $n$ and, by \cref{rem:scope}, the
failure probability is small only when $N$, and hence $m$, is
exponential in $n$; for Gabidulin codes, the bound
of~\cite[Theorem~1.18]{GXYZ} only needs $m$ polynomial in $n$.

\section{Open problems}\label{sec:open}

\paragraph{Small base fields.}
\Cref{thm:main} assumes $q\geq k$. By \cref{rem:SZ-sharp}, this
assumption cannot be removed from \cref{thm:SZ-MRD}, so for $q<k$ an
argument along the lines of \cref{sec:proof} would have to use more
information on $R_{\cV}$ than its degree in each block. For Gabidulin
codes with random evaluation points, \cite{GXYZ} reaches $q\geq k-1$.
Does \cref{conj:ultimate} hold for every $q$?

\paragraph{The loss in the exponent.}
No bound of the form $q^{-E}$ in \cref{thm:SZ-MRD} can have $E>N-k+1$:
if $\xi G$ is a codeword of rank weight $N-k+1$, the linear polynomial
$\xi Y$ vanishes at $Gx$ with probability $q^{-(N-k+1)}$. In the other
direction, if $Q\neq0$ has total degree at most $k-1$, then $Q\circ\Psi$
does not vanish identically on any affine subspace $x_0+V$ of
$\F_q^N$ with $\dim_qV=k$. Indeed, if $v_1,\ldots,v_k$ is a basis of
$V$, the matrix $T=[\Psi(v_1)\mid\cdots\mid\Psi(v_k)]$ is invertible by
\cref{lem:basic-MRD}(2), and $y\mapsto Q(\Psi(x_0)+Ty)$ is a nonzero
polynomial of total degree less than $q$, to which
\cref{lem:finite-grid} applies. Is the factor $\tau_{p,k}2^{k-1}$ in
the exponent necessary, or does a bound of the form
$c_k\,q^{-(N-k+1)}$ hold? Combined with the union bound of
\cref{subsec:proof-main}, such a bound would make
\eqref{eq:main-bound} nontrivial for $N$ of order $k^2n$, the scale
of~\cite[Theorem~1.18]{GXYZ} (see \cref{rem:gabidulin-comparison}).

\paragraph{Fixed rate.}
When $k/n$ is fixed, \cref{thm:main,cor:list-decoding} apply
only with a base field of size growing linearly with $n$
and with $N$, hence $m$, exponential in $n$.
For Gabidulin codes, polynomial extension degrees suffice
under the hypotheses of~\cite{GXYZ,GXYZ25}.
Furthermore, Yuan and Zhu~\cite{YZ26} recently established
capacity-achieving list decodability for random Gabidulin
codes over arbitrary fixed base fields with extension
degree linear in $n$ for a fixed gap to capacity.

Can comparable guarantees be obtained by randomly
puncturing arbitrary MRD codes? In particular, can the
exact higher-order MRD property be achieved at a fixed
rate with extension degree polynomial in $n$?

\paragraph{Other families and explicit puncturings.}
\Cref{thm:main} applies to every MRD code, for instance to the twisted
Gabidulin codes of~\cite{Sheekey}; moreover, many of the known
$[n,k]_{q^m/q}$ MRD codes with $n<m$ are obtained by puncturing square
ones~\cite{BGMN26}. Is a random puncturing of a non-Gabidulin MRD code,
with high probability, still inequivalent to a Gabidulin code? A
natural tool is the characterization of Gabidulin codes in terms of
$\dim(\cC\cap\cC^{[1]})$~\cite{HTM}, where $\cC^{[1]}$ is obtained by
raising every coordinate to the power $q$; note that
$(\cC A)^{[1]}=\cC^{[1]}A$, because $A$ has entries in $\F_q$. A related
question is whether the uniformly random matrix $A$ can be replaced by
an explicit one, or by one generated from fewer random bits.

\paragraph{The Hamming metric.}
The method does not extend to the Ultimate GM--MDS conjecture
of~\cite{BDG}, because the analogue of \cref{thm:SZ-MRD} fails for MDS
codes. For instance, the columns $(1,\alpha,\alpha^2)^T$ of a generator
matrix of a Reed--Solomon code of dimension $3$ all lie on the conic
$Y_0Y_2=Y_1^2$, of degree $k-1=2$, so a uniformly random column
satisfies this nonzero polynomial of degree $k-1$ with probability one.
The proof of \cref{thm:SZ-MRD} rests on the additive structure of the
$q$-system, which has no counterpart for the projective system of an
MDS code. An approach to the Ultimate GM--MDS conjecture along these
lines would need information on the relevant Hall-type determinants
beyond their degree.

\section*{Acknowledgments}
	The author is partially supported by the Italian National Group for Algebraic and Geometric Structures and their Applications (GNSAGA- INdAM).

\section*{Declaration of AI use}

During the preparation of this manuscript, the author used
generative AI tools, including Claude (Anthropic) and
ChatGPT (OpenAI), to assist with literature searches,
bibliographic verification, language editing, exploration
of alternative mathematical arguments, and drafting and
revising portions of the manuscript, particularly Section~3.

The author has independently reviewed and verified all
mathematical arguments, proofs, statements, and references,
and assumes full responsibility for the scientific content
and correctness of the manuscript.

\end{document}